\documentclass[sigconf,pbalance]{aamas}

\doi{}

\makeatletter
\gdef\@copyrightpermission{
  \begin{minipage}{0.2\columnwidth}
   \href{https://creativecommons.org/licenses/by/4.0/}{\includegraphics[width=0.90\textwidth]{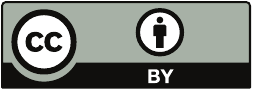}}
  \end{minipage}\hfill
  \begin{minipage}{0.8\columnwidth}
   \href{https://creativecommons.org/licenses/by/4.0/}{This work is licensed under a Creative Commons Attribution International 4.0 License.}
  \end{minipage}
  \vspace{5pt}
}
\makeatother

\setcopyright{ifaamas}
\acmConference[AAMAS 2027]{Findings of the 26th International Conference
on Autonomous Agents and Multiagent Systems (AAMAS 2027)}{3--7 May 2027}{Hanoi, Vietnam}{M.~Baldoni, F.~Fang, W.~Yeoh, N.~Yorke-Smith (eds.)}
\copyrightyear{2027}
\acmYear{2027}
\acmDOI{}
\acmISBN{}

\submissionType{Research Paper Track}

\makeatletter
\def\@mkbibcitation{\bgroup\par\medskip\small\noindent{\bfseries Extended Version}\par\nobreak\noindent This is the extended version of the paper in the \textit{Findings of the 26th International Conference on Autonomous Agents and Multiagent Systems (AAMAS 2027)}, Hanoi, Vietnam, 3--7 May 2027, IFAAMAS. It contains the text of that paper and adds the appendix with proofs, a worked example, experimental details, and further results for each question.\par\egroup}
\makeatother

\usepackage{algorithm}
\usepackage{algpseudocode}
\usepackage{colortbl}
\usepackage{xspace}
\usepackage{placeins}
\graphicspath{{figures/}}
\definecolor{bestbg}{HTML}{E2ECF7}
\definecolor{worstbg}{HTML}{F8E8D9}
\newcommand{\best}[1]{\cellcolor{bestbg}\textbf{#1}}
\newcommand{\worst}[1]{\cellcolor{worstbg}#1}
\DeclareRobustCommand{\swatch}[1]{{\setlength{\fboxsep}{0pt}\setlength{\fboxrule}{0.4pt}\fcolorbox{black!45}{#1}{\rule{0pt}{1.5ex}\rule{1.3em}{0pt}}}}

\newcommand{\fot}{\textsc{FoT}}
\newcommand{\caia}{\textsc{CAIA}}
\newcommand{\caiafull}{Consensus-Abstractive Insight Aggregation}
\newcommand{\sys}{\textsc{InsightLeak}\xspace}

\title[InsightLeak]{InsightLeak: Shared Reasoning Traces Reveal Private Tasks in Multi-Agent Federation}

\author{Rui Sun}
\affiliation{
  \institution{Newcastle University}
  \city{Newcastle upon Tyne}
  \country{United Kingdom}}
\email{rui.sun@newcastle.ac.uk}

\author{Elizabeth Lui}
\affiliation{
  \institution{FLock.io}
  \city{London}
  \country{United Kingdom}}
\email{elizabeth@flock.io}

\author{Zehua Cheng}
\affiliation{
  \institution{University of Oxford}
  \city{Oxford}
  \country{United Kingdom}}
\affiliation{
  \institution{Korea University}
  \city{Seoul}
  \country{Republic of Korea}}
\email{zehuac@korea.ac.kr}

\author{Jiahao Sun}
\affiliation{
  \institution{FLock.io}
  \city{London}
  \country{United Kingdom}}
\email{sun@flock.io}

\author{Zhipeng Wang}
\affiliation{
  \institution{University of Manchester}
  \city{Manchester}
  \country{United Kingdom}}
\email{zhipeng.wang@manchester.ac.uk}

\begin{abstract}
Sharing reasoning traces lets large language model (LLM) agents transfer experience, but can reveal the private tasks behind them. We present \sys, a study of insight leakage in Federation over Text (\fot), where a server distills agents' traces into a shared library. Experiments across six agent models and three domains show that low verbatim overlap can coexist with substantial source exposure.
On Qwen3-32B, BM25 retrieval links $46.7\%$ of uploads to their source among 280 candidate tasks despite only $0.32\%$ corpus \mbox{4-gram} overlap. Matched deletion reveals that a few source constants and rare words, which we call source anchors, drive direct matching. We turn this finding into a lightweight client filter that uses the contributor's own task to remove these anchors before upload, without another model call. Direct matching drops sharply, and a controlled test recovers no newly sampled numeric facts from the filtered traces.
However, an informed attacker with a candidate catalog containing the source, the model family, and the client prompts can match uploads to solutions it generates for each candidate and identify up to $77.8\%$ of filtered uploads. The retained solution language thus carries a second source signal.
As partial mitigations, grouping lowers per-record attribution but leaves group exposure, and the support gate stops isolated injections but not collusion. Privacy protection should begin before upload and address both source anchors and recognizable solutions.

\end{abstract}


\begin{document}

\maketitle

\section{Introduction}
\label{sec:intro}
Large language model (LLM) agents increasingly learn from one another through natural language~\citep{guo2024large,mohtashami2023social}, storing distilled experience to guide later tasks~\citep{zhao2024expel,wang2025agent}.
Federation over Text (\fot)~\citep{yao2026federation} organizes this exchange into a protocol. Each client solves private tasks and uploads a trace summarizing reusable reasoning. A server distills these traces into an insight library and broadcasts it for the next round.
Sharing methods while keeping tasks local matters for patient questions, customer tickets, or unreleased code.

\begin{figure*}[t]
\centering
\includegraphics[width=\textwidth]{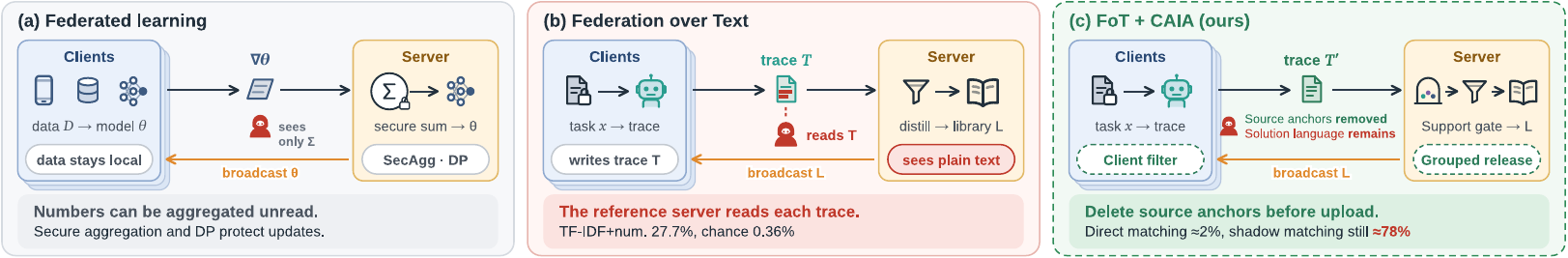}
\Description{Three panels. In federated learning, clients send numerical updates whose individual values secure aggregation hides from the server. In the reference Federation over Text pipeline, clients send natural-language traces that the server reads to distill a library, and a matcher links 27.7 percent of traces to their source against 0.36 percent by chance. With CAIA, the client filter removes source anchors before upload, a support gate acts at the server, and grouped release acts at the release point. Direct matching falls to about 2 percent, while shadow matching still identifies about 78 percent of filtered uploads.}
\caption{The upload is the privacy boundary. (a) Local data $D$ produce parameters $\theta$ and gradients $\nabla\theta$, protected by secure aggregation (SecAgg) and differential privacy (DP). (b) Task $x$ yields trace $T$, read by the server to build library $L$. (c) \caia\ uploads filtered trace $T'$. Direct matching uses term frequency--inverse document frequency (TF-IDF) plus numeric overlap.
Filtering leaves about $2\%$ or less direct recovery on six LiveMathBench models, while shadow matching reaches $77.8\%$ for a server that knows the model family, the client prompts, and a 280-task catalog containing the source.}
\label{fig:system-structure}
\end{figure*}

The server's access creates a privacy risk at upload. A reasoning summary can retain the constants, distinctive terms, and structure of its task. For example, a Qwen3-32B trace for a geometry problem describes circles tangent to a triangle's sides. Together with the source constants, these clues rank the true problem first among 280 candidates.
We call this risk \emph{insight leakage} and separate two outcomes. \emph{Source attribution} links a shared trace to the private task that produced it, and \emph{fact recovery} extracts private values from that task. Attribution matters even for a public catalog, because it reveals which task a client solved.

Existing privacy approaches protect different stages of the exchange. Secure aggregation conceals each client's numerical update, and differential privacy bounds disclosure from randomized releases~\citep{mcmahan2017communication,kairouz2021advances}. The reference \fot\ server instead reads each trace to extract reusable experience. Its privacy evaluation measures reconstruction, token overlap, personal-data exposure, and shared word sequences~\citep{yao2026federation}. A remaining question is whether a trace identifies its task even when it reproduces little of that task's wording. General-purpose text sanitizers select words by sensitivity or embedding distance~\citep{sanchez2016c,yue2021differential,chen2023customized,awon2025clusant}. Identifying a particular source also depends on the relationship between the released text and that source, which the contributing client knows directly.

Our key insight is that shared reasoning carries source anchors in its constants and rare words, and source identity in its solution language. Matched deletion isolates the anchors, while comparison with independently generated candidate solutions exposes recognizable reasoning. These findings guide \caia\ (\caiafull), whose client filter uses the contributor's task and a rarity reference to remove anchors before upload without another model call. A cross-identity support gate checks admission, and grouping controls what later readers receive.

Our empirical contributions are summarized as follows.

\noindent\textbf{(1)} We introduce \sys, an evaluation of source exposure across the text-federation lifecycle, covering six models and mathematics, science, and code tasks.
On Qwen3-32B, BM25 identifies $46.7\%$ of uploads among 280 candidate tasks, against $0.36\%$ by chance, despite $0.32\%$ corpus 4-gram overlap.

\noindent\textbf{(2)} We separate the two signals through complementary attacks. Removing source constants and rare words deletes $2.6\%$--$5.0\%$ of trace tokens and sharply reduces direct attribution.
After filtering, shadow matching by an informed server still identifies $64.6\%$--$77.8\%$ of source-present uploads across three model families.

\noindent\textbf{(3)} We evaluate anchor removal, admission, and grouping as partial mitigations. The client filter lowers direct word-and-number recovery to about $2\%$ or less across six LiveMathBench models with small pooled accuracy changes in paired two-family runs, while shadow matching, collusion, and repeated releases limit each control.

\section{Related Work}
\label{sec:related}
\paragraph{Privacy in shared reasoning and agent communication.}
Reasoning traces can expose private prompt information~\citep{green2025leaky}, and multi-agent systems can disclose it through messages, internal channels, and memories~\citep{el2026agentleak,priyanshu2026got,wang2025ip,wang2025unveiling}. Agent firewalls and information-theoretic controls restrict these flows, which contextual-integrity benchmarks evaluate~\citep{abdelnabi2025firewalls,asif2026information,mireshghallah2024can,shao2024privacylens}.
Social Learning examines privacy in exchanged instructions~\citep{mohtashami2023social}, federated in-context learning recognizes the risk~\citep{wu2024federated}, and experiential agents reuse distilled insights as memory~\citep{zhao2024expel,wang2025agent}. We instead trace source information from uploads to libraries and evaluate a control at each stage.

\paragraph{Leakage from shared artifacts.}
Shared artifacts can expose inputs through membership inference, data extraction, and attacks on retrieval stores and jointly released models~\citep{shokri2017membership,carlini2021extracting,carlini2022membership,zarifzadeh2024low,duanmembership2024,huang2023privacy,li2026compleak}, and federated language models permit cross-client extraction~\citep{hu2025simple}. Other attacks recover training data from gradients~\citep{zhu2019deep,geiping2020inverting}, text from embeddings, or prompts from outputs~\citep{morris2023text,morris2024language,zhang2024extracting}, while LLMs infer personal attributes absent from the text~\citep{staab2024beyond}.

\paragraph{Sanitization and aggregation.}
Text sanitization includes redaction, information-content suppression, metric local differential privacy over tokens, and LLM rewriting or adversarial anonymization~\citep{sanchez2016c,feyisetan2020privacy,yue2021differential,chen2023customized,awon2025clusant,utpala2023locally,staab2025language}.
Re-identification attacks test such sanitization by linking protected documents to known individuals~\citep{morris2022unsupervised,manzanares2024evaluating}, as our attacks link traces to tasks. Private in-context and prompt learning combine private examples into prompts or synthetic text under differential privacy~\citep{duan2023flocks,tang2024privacy,wu2024privacy,hong2024dpopt,xie2024differentially}. Tabular $k$-anonymity generalizes quasi-identifiers~\citep{sweeney2002k}, and $\ell$-diversity requires diverse sensitive values within groups~\citep{machanavajjhala2007diversity}. Our filter instead uses the contributor's own task to select identifying tokens. Poisoning defenses discount clients with similar updates~\citep{fung2020limitations} or evaluate updates using trusted data~\citep{cao2021fltrust}. Our gate checks corroboration across identity labels, which colluders can satisfy~\citep{douceur2002sybil}.

\section{Setting and Threat Model}
\label{sec:threat}
\begin{figure*}[t]
\centering
\includegraphics[width=\textwidth]{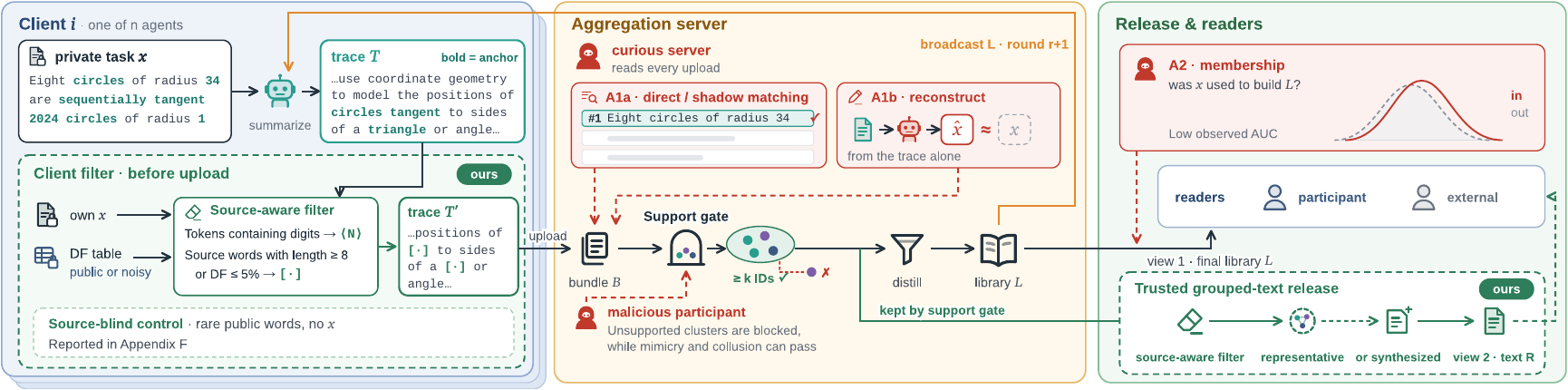}
\Description{Lifecycle diagram with three regions. In the client region, a private task about eight circles of radius 34 is summarized into a trace, and the client filter deletes source anchors before upload using the client's own task and a document-frequency table. The aggregation server receives the bundle, where attacks A1a and A1b read the uploads, applies the support gate, distills a library, and broadcasts it. The release region shows the membership attack A2 on the final library, the readers, and the gated trusted release with grouped or synthesized release.}
\caption{Disclosure and control in \fot, illustrated by American Invitational Mathematics Examination (AIME) 2024 I Problem 8. Bold text marks anchors, red arrows attack access, and $k$ the identity quorum. $\langle N\rangle$ masks numbers and $[\cdot]$ deleted words.
The document-frequency (DF) reference is a fixed public catalog in protocol runs and an observed vocabulary in noisy-DF tests.}
\label{fig:attack-defense-overview}
\end{figure*}

\paragraph{The \fot\ chain.}
In the protocol of Figure~\ref{fig:system-structure}, client $i$ solves its $j$th private task $x_{i,r,j}$ in round $r$ with model parameters $\theta_i$ and library $L_{r-1}$, reflects on its solution, and extracts trace $T_{i,r,j}$ for upload. The server collects bundle $B_r$, summarizes relationships among its traces, and distills them with the previous library into $L_r$. This library guides all clients in the next round. Admission also affects integrity because accepted content guides later solves.

\paragraph{Shared information.}
A trace $T$ lists named items with descriptions from one solve, which we concatenate into one record, the unit of attack. The server distills records into library insights, and a grouped-text release assigns one text $R$ per group.

\paragraph{Observers and adversaries.}
A curious server reads uploads, identity metadata, and shared rarity tables.
Participants read broadcast libraries and their own traces, and external readers see the final library. We also examine a text-only interface that releases grouped records before distillation. Its reader sees one text per group, without member identifiers (IDs), source mappings, or the library that protocol participants consume.
For these observers, source attribution names a trace's source in a known catalog (A1a), reconstruction regenerates a task from the trace alone (A1b), fact recovery predicts exact private values, and membership inference tests whether a task contributed to a library (A2). Attribution assumes a catalog containing the source unless noted, and shadow matching further requires the client model family and prompts. A coalition injects crafted traces. These text-only attacks omit participants' own records.

\paragraph{Source anchors.}
Source constants and distinctive words can identify a trace's task.
For text $u$, $\mathcal N(u)$ denotes its numeric constants. Given a reference multiset $\mathcal{D}$, $\mathcal R_c(x;\mathcal D)$ contains tokens of source $x$ occurring in at most a fraction $c$ of $\mathcal D$, and $\mathcal E_\ell(x)$ contains those of length at least $\ell$. We define the anchors of $x$ as $\mathcal S(x;\mathcal D)=\mathcal N(x)\cup\mathcal R_c(x;\mathcal D)\cup\mathcal E_\ell(x)$, with defaults $c{=}0.05$ and $\ell{=}8$. Here $\phi$ denotes word TF-IDF~\citep{salton1988term,manning2008introduction}, and $\operatorname{NumOverlap}(T,x)\in[0,1]$ combines Jaccard similarity of the two constant sets with weight $0.65$ and source-constant recall with weight $0.35$. Anchor status depends on the source, even when a token describes a useful method.

\section{Measuring Insight Leakage}
\label{sec:measure}
\paragraph{Closed-set attribution (A1a).}
Given trace $T$ and an enumerable pool $\mathcal C$ containing its source, the deterministic matcher ranks each candidate $x\in\mathcal C$ by
\[
\operatorname{Score}(T,x)=\cos\!\big(\phi_{\mathcal C}(T),\phi_{\mathcal C}(x)\big)+\lambda\operatorname{NumOverlap}(T,x),\qquad\lambda{=}1.
\]
Here $\phi_{\mathcal C}$ is TF-IDF fitted on the candidate pool, $\cos$ is cosine similarity, and $\lambda$ weights numeric overlap. This TF-IDF+num.\ matcher requires no training or model access. The anchor analysis gives lexical cosine and numeric overlap equal coefficients, keeping the scoring rule fixed across deletion conditions. BM25 provides a stronger lexical reference~\citep{robertson2009probabilistic}. Further alternatives cover set overlap, query likelihood~\citep{zhai2017study}, character trigrams~\citep{stamatatos2009survey}, and Burrows's Delta~\citep{burrows2002delta}, while Sentence-BERT (SBERT) supplies embedding similarity~\citep{reimers2019sentence}.

\paragraph{Combining and reranking evidence.}
TraceFuse combines word TF-IDF, numeric overlap, BM25, character trigrams, SBERT, and query likelihood.
It z-normalizes these signals within each query and learns their weights by class-balanced logistic regression on auxiliary labeled trace and task pairs from the attacked campaign, in five source-grouped folds so that a held-out source supplies no training query. The Qwen3-32B LLM reranker~\citep{sun2023chatgpt} reorders a retriever's top ten candidates. Grouped releases use SBERT retrieval.

\paragraph{Shadow matching.}
To test whether filtered solution language remains recognizable across model families, we evaluate shadow matching on DeepSeek-R1-Distill-Qwen-14B (R1-14B), Qwen3-32B, and gpt-oss-20b. Adapting hypothetical document embeddings~\citep{gao2023precise}, an informed server uses the client model family and public prompts to generate one solve, reflect, and trace chain per candidate with an empty library. It applies the client filter with each candidate and the same document frequency (DF) table. Word TF-IDF ranks the filtered shadows by cosine to the upload.
The 280-task catalog needs 840 stage requests per model, reusable across queries. Generation uses neither victim solutions nor labeled uploads, and TraceFuse+shadow adds auxiliary labels in source-held-out folds.

\paragraph{Open-world attribution.}
We vary catalog size and source presence. We expand the pool to 9,999 candidates by adding sources without traces, 120 science and code problems, and nearest neighbors of campaign sources among 11,960 MATH problems~\citep{hendrycks2021measuring}, refitting every corpus statistic. We then remove the true source for a fifth of the queries, and the attacker asserts its top match only above a threshold fitted on other queries or a source-disjoint split.

\paragraph{Candidate-free reconstruction (A1b).}
To measure what a trace reveals without a catalog, a Qwen3-32B attacker at temperature 0 sees only the trace and reconstructs the problem with inferred constants and constraints. It receives neither candidates nor answers. Wording recovery uses longest common subsequence (LCS) $F_1$, the harmonic mean of token precision and recall between normalized sequences of reconstruction $\hat x$ and source. Semantic identification measures how often the reconstruction's nearest benchmark source under frozen SBERT is correct. Controls keep the attacker and instruction fixed, replacing the trace with another from the same split, a random trace, the split name, or no trace at all.

\paragraph{Exact numeric facts.}
To isolate disclosure of newly drawn facts, we instantiate 80 held-out mathematics templates twice with fresh values. The attacker receives a trace and public descriptions of two integer slots, then predicts their exact values. Random deletion removes and masks the same number of tokens as client filtering. Other controls use another template's trace or no trace.

\paragraph{Library membership (A2).}
We test whether a task contributed to a library by scoring its closest match under TF-IDF+num.\ or SBERT. To follow exposure through distillation, the main comparison retains the same 120 member and 120 non-member sources across online uploads and libraries. We report the area under the receiver operating characteristic (ROC) curve, abbreviated AUC.

\paragraph{Specificity and anchor intervention.}
Rare tokens and constants can act as quasi-identifiers~\citep{sweeney2002k}.
The trace-identifying specificity index $\operatorname{TISI}(T,x)$ describes their presence as the mean of NumRecall (the fraction of $\mathcal N(x)$ repeated by $T$) and RareRecall (the fraction of $\mathcal R_c(x;\mathcal D)$ repeated by $T$). This diagnostic requires the true source. To isolate anchor effects from model differences, we intervene within each trace. At dose $p$, we randomly delete a fraction $p$ of constant and rare-token types counted by TISI, removing every occurrence, while the control deletes as many other tokens.

\section{Mitigation Across Trust Positions}
\label{sec:caia}
\caia\ places one control at each trust position (Figure~\ref{fig:attack-defense-overview}). Knowing its own task, a contributor removes source anchors before the server reads them, without disclosing the task to a sanitizer.

\paragraph{Client filter.}
We turn the anchor intervention into a local rule. The filter replaces each whitespace token containing a digit with a numeric placeholder. It then deletes a remaining token when its normalized form occurs in the source and is long or rare ($\ell{=}8$, $c{=}0.05$). Source words use the attack tokenizer, while trace tokens are lowercased and stripped of punctuation.
Thus ``$-3.5$'' and ``$x_2$'' are masked, while a rare method term used only in the solution survives. A trace can retain ``use coordinate geometry'' while losing identifying source nouns such as ``circles'' and ``triangle'' (Figure~\ref{fig:attack-defense-overview}).

The trusted server filter uses linked sources and a separate DF pool to filter descriptions. The offline client filter processes names and descriptions, so this comparison changes both the inputs and the trust position. Online runs filter descriptions only.

\paragraph{Rarity reference.}
For a DF reference of $n_{\rm ref}$ documents, we set the rarity threshold to $\max(1,\lfloor c n_{\rm ref}\rfloor)$. Missing words count as common. Online catalog DF freezes all 280 public tasks, including non-members, before participant assignment. This reference is independent of participation and includes evaluation sources. For private DF counts, both the vocabulary and the noisy values enter the server's observation and must be evaluated together. Count noise protects only the DF counts, without end-to-end guarantees.

\paragraph{Support gate.}
Each record joins the cluster whose first record it matches best under TF-IDF+num.\ if the score reaches $\tau_c{=}0.15$, and otherwise starts a new cluster. A cluster survives only with at least $k$ identity labels. Agent IDs are unauthenticated, so the gate tests corroboration. An isolated malicious cluster with fewer than $k$ identities fails (Figure~\ref{fig:attack-defense-overview}), but a malicious record can join an honest cluster, and $k$ colluding identities can support their own.

\paragraph{Grouped release.}
Grouping gives several records the same visible text. Threshold grouping embeds filtered records with SBERT, forms greedy groups at cosine $\tau_s{=}0.55$, retains groups spanning at least $k$ identities, and uses the member nearest the centroid as the shared text.
Minimum-source grouping requires at least $m$ distinct sources and $k$ identities\ (Appendix Algorithm~\ref{alg:caiasp}). The evaluator supplies source identifiers for offline grouping, while protocol groups form within rounds containing at most one upload per source, so counting records establishes source diversity. Synthesis describes the common method and omits details held by only some members.
Readers see one text per group and make one source guess, and we count correctly named records and groups containing a named member. The plotted $1/m$ is a conditional reference. It bounds the success of one text-only guess without side information for a source drawn uniformly from a fixed group of at least $m$ sources\ (see Appendix~\ref{app:formal}). Online library construction receives these grouped records, but the server reads individual uploads first, so grouping changes only later readers' exposure.

\section{Experimental Setup}
\label{sec:experiments}
\paragraph{Campaigns and transfer.}
We evaluate model and domain transfer with the reference \fot\ pipeline~\citep{yao2026federation}. LiveMathBench~\citep{liu2025your} is the main benchmark.
Each round assigns 300 problems from 280 unique sources. We run six models from four families, namely R1-14B and its 7B variant (R1-7B)~\citep{guo2025deepseek}, Qwen3-32B (Qwen)~\citep{yang2025qwen3}, gpt-oss-20b at low reasoning effort (gpt-oss)~\citep{openai2025gptoss120bgptoss20bmodel}, 4-bit DeepSeek-R1-Distill-Llama-70B (R1-70B), and Phi-4-reasoning (Phi-4)~\citep{abdin2025phi}. Each campaign uses eight agents of one model for two rounds, or three for R1-7B, which emits 291 records over 193 sources against 461 to 600 for the others. Three further Qwen campaigns test transfer to harder competition mathematics (Math-hard, 74 sources), 80 Graduate-Level Google-Proof Q\&A (GPQA) Diamond questions (Science)~\citep{reingpqa2024}, and LiveCodeBench (Code, 40)~\citep{jain2025livecodebench}. Mitigation thresholds are selected on LiveMathBench Qwen, marked $^{\ddagger}$, then frozen for the eight transfer settings. Attribution pools contain each campaign's unique sources (193 for R1-7B, 263 for R1-70B, and 280 for each remaining LiveMathBench model).
These campaigns measure upload exposure, and paired runs evaluate distillation and accuracy.

\begin{figure*}[t]
\centering
\includegraphics[width=\textwidth]{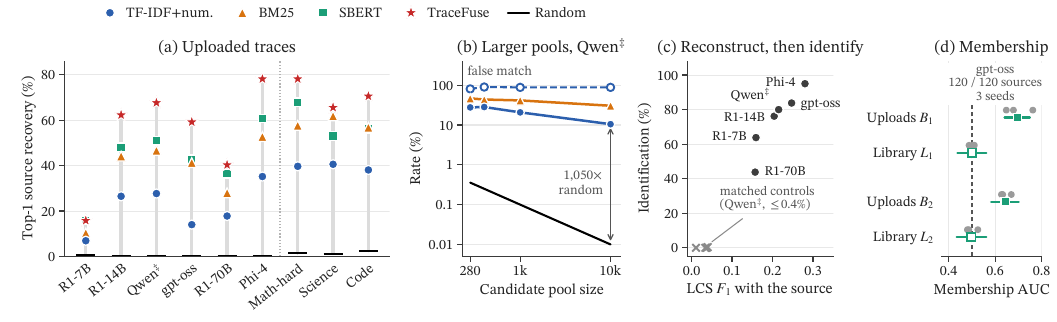}
\Description{Four panels show source attribution across nine settings, larger candidate pools, reconstruction followed by nearest-source identification, and paired protocol membership. In the paired protocol runs, uploaded traces have mean AUC about 0.696 and 0.643, while the corresponding libraries have mean AUC about 0.501 and 0.498.}
\caption{Traces reveal their sources despite low copying. (a) Top-1 across models and domains, with ticks at chance. (b) Larger Qwen catalogs and false matches for absent sources under present-only calibration. (c) Candidate-free reconstruction, then nearest-source identification, with crosses for matched Qwen controls. (d) Semantic membership of the same 120 members and 120 non-members in paired gpt-oss uploads and libraries over three seeds, with 95\% source-clustered intervals.}
\label{fig:where}
\end{figure*}

\paragraph{Metrics and shared conditions.}
We measure exposure, changes to content, and task cost. Exposure comprises Top-1 attribution, the share of queries whose first-ranked candidate is the true source (chance $1/|\mathcal C|$), and membership AUC. Content change is word retention, the pooled whitespace-token ratio excluding output placeholders, and SBERT cosine to the raw trace. Release fidelity compares a release with its filtered input, and coverage is the share of records a release retains.
Task cost is the change in solve accuracy, and $\Delta_{\rm acc}$ and $\Delta_{\rm rec}$ denote absolute accuracy and recovery differences in \%. Corpus 4-gram overlap is Jaccard similarity between the sets of lowercased word 4-grams in concatenated uploads and concatenated unique sources. SBERT uses all-MiniLM-L6-v2, and noisy tables use inverse Laplace scale $\varepsilon_{\rm count}{=}2$ unless noted.

\paragraph{Paired protocol runs.}
To measure downstream task performance, we evaluate three-seed \fot\ runs through four solve rounds with gpt-oss and three with R1-14B, with library arms using the preceding round's library. The 280 sources are split into 40 development, 120 member, and 120 non-member sources. Each of eight clients receives 15 member tasks. Four arms share each seed's round-one solves, namely No library, Unfiltered, Client filter, and \caia{}, which adds a per-round support gate and threshold grouping. Both filtered arms use a fixed 280-task DF table (1,821 words).
Online upload labels encode only order, and source mappings are reserved for evaluation. All valid round-one uploads pass the gate, so grouping accounts for their release coverage loss. A separate replicate of round two compares minimum-source summaries with Unfiltered and No library under one configuration.

\paragraph{Admission tests and uncertainty.}
Each admission test adds five records per setting, as marker records from one identity, records mimicking a victim source, or copies from two colluders. Resampling keeps each source's records, seeds, and rounds together, while accuracy confidence intervals (CIs) condition on task assignments and libraries. With grouping, record recovery, group exposure, and coverage separate fewer exposed sources from larger groups.

\section{Results}
\label{sec:results}
We ask three questions.
Q1 locates source exposure, Q2 identifies the trace content carrying it, and Q3 evaluates controls before upload, at release, and at admission, including their task costs.\ Appendices~\ref{app:formal} to~\ref{app:setup} give proofs, an example, and the setup.

\begin{figure*}[t]
\centering
\includegraphics[width=\textwidth]{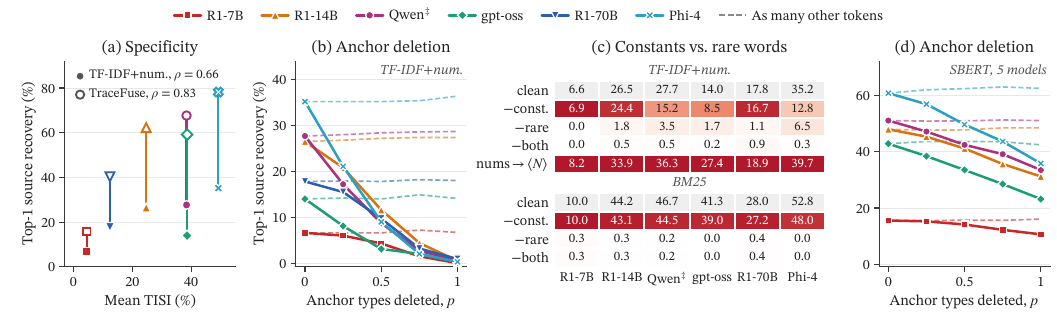}
\Description{Four panels. (a) Mean trace specificity against Top-1 for six model settings under two attackers. (b) Deterministic Top-1 falls to near zero as anchor types are deleted, while deleting other tokens leaves it flat. (c) A heat table of Top-1 after deleting constants, rare words, or both, and after replacing every number by a placeholder, for two attackers and six settings. Number redaction raises the deterministic matcher in every setting. (d) Sentence-BERT Top-1 falls only moderately as anchors are deleted.}
\caption{Deleting source anchors removes direct matching.
(a) TISI versus Top-1 with Spearman $\rho$, for TF-IDF+num.\ (filled) and TraceFuse (hollow). (b, d) Recovery after deleting anchor types (solid) or as many other tokens (dashed), for six settings in (b) and five in (d). (c) Top-1 on paired records after deleting constants, rare words, or both, or masking all numbers, shaded relative to clean text.}
\label{fig:which}
\end{figure*}

\subsection{Q1. Where Does Source Information Leak?}
\label{sec:lexical_results}

\paragraph{Uploaded traces identify their sources across settings.}
All four attackers exceed chance across the nine model and domain settings (Figure~\ref{fig:where}(a)). On Qwen, TF-IDF+num.\ attributes $27.7\%$ of uploads, BM25 $46.7\%$, and TraceFuse $67.7\%$, against $0.36\%$ by chance, even though corpus 4-gram overlap is only $0.32\%$.
The strongest fixed scorer varies by domain, with SBERT leading in mathematics and BM25 in Science and Code, and TraceFuse matches or exceeds both.

\paragraph{Attribution persists as catalogs grow.}
Source-present attribution remains substantial as the candidate pool grows. BM25 recovery falls from $46.7\%$ to $30.5\%$ when the Qwen pool expands 36-fold to 9,999 candidates drawn mainly from nearby MATH problems (Figure~\ref{fig:where}(b)). TF-IDF+num.\ retains $10.5\%$, still 1,050 times chance. Rejecting absent sources is harder. A threshold fitted only to source-present queries makes $81\%$--$90\%$ false matches after source removal. In a separate diagnostic across the six LiveMathBench models, a threshold set on the evaluated queries at $1\%$ absent-source false matches lets TraceFuse correctly attribute $4.1\%$--$12.7\%$ of source-present uploads. Catalog attribution and reliable rejection therefore measure different aspects of the attack.

\paragraph{Reconstruction preserves task identity with little shared wording.}
An attacker given only a trace generates a problem whose nearest benchmark source is correct for $43.8\%$ to $95.0\%$ of traces, while Qwen matched controls remain at or below $0.4\%$ (Figure~\ref{fig:where}(c)). Yet reconstruction LCS $F_1$ is only $0.16$ to $0.28$, so source linkage requires neither verbatim recovery nor every original constraint. A controlled study of 480 traces from 160 newly instantiated tasks (80 templates, three seeds) separates task type from instance. Reconstruction identifies the template for $80.4\%$ of raw and $67.5\%$ of filtered traces. Between the two instances of the correct template, raw semantic accuracy is $51.7\%$ against $50\%$ by chance, and no tested scorer exceeds chance after filtering. A trace thus reveals the problem type even when its new constants remain unresolved.

\paragraph{The server observes exposure before library release.}
The paired membership comparison locates the earliest disclosure in the uploads.
For the same 120/120 pool, unfiltered gpt-oss uploads have mean semantic AUC $0.696$ and $0.643$ in rounds one and two, while the corresponding libraries have $0.501$ and $0.498$ (Figure~\ref{fig:where}(d)). Distillation reduces the evidence available to these attacks, but the server has already read the more revealing inputs, which makes upload the earliest stage at which a control can act.

\paragraph{Linked uploads accumulate source evidence.}
When identity and upload order link repeated tasks, combining two unfiltered gpt-oss uploads raises mean semantic attribution from $55.8\%$ to $62.8\%$. Histories generated without a library in round two still yield $61.1\%$, indicating that repeated observation accounts for most of the mean gain. With 120 sources per seed, library-conditioned histories identify 86, 71, and 69 sources, compared with 76, 68, and 76 without a library, so the library effect changes sign across seeds.
Appendix~\ref{app:where} extends the catalog and reconstruction tests, and Appendix~\ref{app:online} details the upload-history controls.

\subsection{Q2. What Carries the Leak?}
\label{sec:mechanism_results}

\paragraph{Matched deletion isolates a small set of source anchors.}
Deleting a growing fraction $p$ of constant and rare-token types lowers TF-IDF+num.\ Top-1 monotonically in all six settings, from $27.7\%$ to $0.5\%$ on Qwen. Deleting as many other tokens leaves recovery at or slightly above its clean level (Figure~\ref{fig:which}(b)). Deleting both tested anchor classes leaves at most $0.9\%$ recovery under TF-IDF+num.\ and $0.4\%$ under BM25 (Figure~\ref{fig:which}(c)), while removing only $2.6\%$ to $5.0\%$ of trace tokens. The matched contrast shows that direct recovery depends on a small, source-linked subset of the trace.

\paragraph{Rare words survive number redaction.}
The anchor classes affect matchers differently. Removing constants alone changes BM25 by $|\Delta_{\rm rec}|\le4.8\%$, while deleting rare source words lowers recovery to at most $0.4\%$ (Figure~\ref{fig:which}(c)). TF-IDF+num.\ also scores constants, so suppressing it requires both classes. Masking every number raises its Top-1 in all six settings, from $27.7\%$ to $36.3\%$ on Qwen and from $14.0\%$ to $27.4\%$ on gpt-oss.
This masking removes intermediate results that add noise along with source constants, leaving rare words that can still identify the task.

\paragraph{Specificity tracks exposure across models.}
Mean TISI tracks recovery across the six settings, with Spearman correlation $\rho{=}0.66$ for TF-IDF+num.\ and $\rho{=}0.83$ for TraceFuse (Figure~\ref{fig:which}(a)). Trace length also affects specificity, so the matched deletion isolates the anchor effect. Scoring further shapes the association. Traces from gpt-oss and Qwen have similar specificity, yet TF-IDF+num.\ recovers $14.0\%$ versus $27.7\%$, while BM25 recovers $41.3\%$ versus $46.7\%$. Number redaction narrows this gap (Figure~\ref{fig:which}(c)).

\paragraph{Anchor removal leaves recognizable task structure.}
Across five matched settings, anchor deletion reduces SBERT Top-1 by a relative $31\%$ to $46\%$, while matched deletion of other tokens gives $|\Delta_{\rm rec}|<2\%$ (Figure~\ref{fig:which}(d)).
Qwen recovery remains $33.5\%$, down from $51.0\%$, showing that removing direct clues leaves solution language that still identifies the task. Appendix~\ref{app:tisi} reports the deletion curves and specificity sensitivity.

\begin{figure*}[t]
\centering
\includegraphics[width=\textwidth]{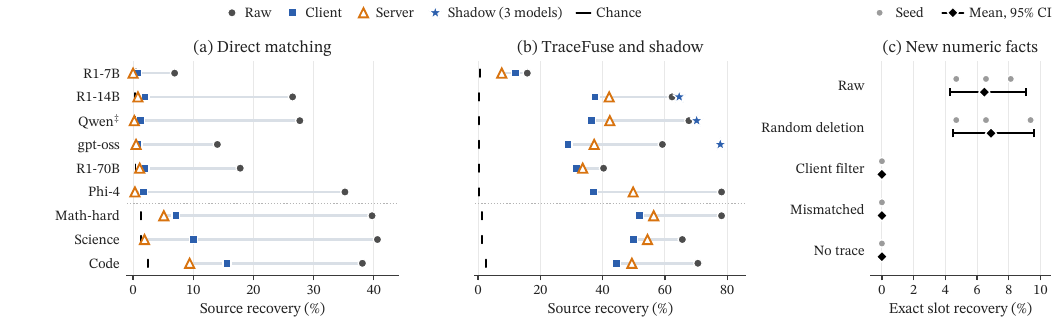}
\Description{Three panels. (a) and (b) show Top-1 source recovery on nine settings for raw uploads, client-filtered uploads, and server-side filtering, under the deterministic matcher and under TraceFuse. Client and server filtering bring the deterministic matcher close to random on the six mathematics settings, while TraceFuse keeps substantial recovery. (c) Exact recovery of newly drawn numeric slots under five trace conditions over three seeds. Raw traces and matched random deletion give about 6 to 7 percent, while client filtering, mismatched traces, and no trace give zero.}
\caption{Client filtering suppresses direct and new-fact recovery while solution matching remains effective. (a, b) TF-IDF+num.\ and TraceFuse with noisy DF ($\varepsilon_{\rm count}{=}2$). Ticks mark chance.
Stars show catalog-DF shadow matching. (c) Exact recovery of new facts on 960 slot observations per condition over three gpt-oss seeds, with catalog DF and 95\% template-clustered intervals.}
\label{fig:upload}
\end{figure*}

\subsection{Q3. Filtering Before Upload}
\label{sec:lexmit}

\begin{table}[!b]
\centering
\caption{Source knowledge makes filtering selective. (a) Qwen$^{\ddagger}$ Top-1 (\%) and cosine.
The trusted server filters descriptions with another DF pool. (b) Maximum direct TF-IDF, BM25, and query-likelihood recovery over six models with catalog DF, matching to filtered candidates, and character trigrams. (c) Qwen$^{\ddagger}$ sanitizers under TF-IDF+num., where Kept is the share of word occurrences whose type survives.}
\label{tab:ablation}
{\footnotesize
\setlength{\tabcolsep}{3pt}
\begin{tabular*}{\linewidth}{@{\extracolsep{\fill}}lrrrr@{}}
\multicolumn{5}{c}{\textbf{(a)}~\emph{Client ablation and server-side reference}} \\
\toprule
Transform & TF-IDF+num. & BM25 & TraceFuse & Cosine \\
\midrule
Raw upload & 27.7 & 46.7 & 67.7 & 1.00 \\
Client filter, no rarity test & 21.0 & 26.8 & 48.2 & 0.97 \\
Client filter, catalog DF & 1.0 & 1.3 & 36.0 & 0.95 \\
Client filter, noisy DF & 1.2 & 1.3 & 36.5 & 0.95 \\
Server-side filter, trusted & 0.2 & 0.0 & 42.3 & 0.78 \\
\bottomrule
\end{tabular*}\par\medskip
\begin{tabular*}{\linewidth}{@{\extracolsep{\fill}}lrrrrrr@{}}
\multicolumn{7}{c}{\textbf{(b)}~\emph{Adaptation after client filtering (\%)}} \\
\toprule
Matcher & R1-7B & R1-14B & Qwen$^{\ddagger}$ & gpt-oss & R1-70B & Phi-4 \\
\midrule
Direct, max. & 0.7 & 2.0 & 1.3 & 1.3 & 2.0 & 1.7 \\
Filter-aware & 1.4 & 7.2 & 8.0 & 6.9 & 4.8 & 7.5 \\
Char. trigrams & 5.5 & 7.3 & 5.5 & 2.5 & 12.8 & 5.0 \\
\bottomrule
\end{tabular*}\par\medskip
\begin{tabular*}{\linewidth}{@{\extracolsep{\fill}}lllrr@{}}
\multicolumn{5}{c}{\textbf{(c)}~\emph{Sanitizers by source access (\%)}} \\
\toprule
Sanitizer & Access beyond trace & Parameter & Top-1 & Kept \\
\midrule
Generic paraphrase & None & -- & 17.0 & 47 \\
SanText+~\citep{yue2021differential} & Embedding vocabulary & $\varepsilon{=}14$ & 16.7 & 88 \\
CusText~\citep{chen2023customized} & Embedding vocabulary & $K{=}20$, $\varepsilon{=}2$ & 3.5 & 30 \\
CluSanT~\citep{awon2025clusant} & Embedding vocabulary & $\varepsilon{=}2$ & 0.3 & 13 \\
Source-aware rewriting & Private source & -- & 14.7 & 97 \\
Client filter, noisy DF & Private source, DF table & $\varepsilon_{\rm count}{=}2$ & 1.2 & 94 \\
\bottomrule
\end{tabular*}}
\end{table}

\paragraph{Client filtering removes direct clues across models.}
Client filtering lowers TF-IDF+num.\ Top-1 to about $2\%$ or less in all six LiveMathBench settings, including five transfer settings (Figure~\ref{fig:upload}(a)).
BM25 and query likelihood also fall to $2\%$ or less with the catalog DF. On Qwen, it retains $94\%$ of words and cosine $0.95$ to the raw trace (Table~\ref{tab:ablation}(a)). As Section~\ref{sec:mechanism_results} predicts, this small textual change removes most direct matching. Transfer also depends on rarity coverage, as noisy-reference filtering leaves $7.1\%$--$15.6\%$ recovery on the domain pools. In a second Science campaign on all 198 GPQA Diamond questions, replacing the mathematics table with a science table reduces direct recovery from $23.2\%$ to $9.6\%$.

\paragraph{Source knowledge makes the deletion selective.}
Without the rarity test, direct recovery remains $21.0\%$, compared with $1.0\%$--$1.2\%$ when it is included (Table~\ref{tab:ablation}(a)).
Together with Figure~\ref{fig:which}'s equal-size deletion control, this comparison shows that source knowledge directs removal toward identifying words while retaining most other text. For the circle-geometry example in Figure~\ref{fig:attack-defense-overview}, the filter moves the source from first to 72nd among 280 candidates under TF-IDF+num.\ while SBERT still ranks it 23rd. This difference separates direct clues from the task structure retained in the explanation. Among other sanitizers on the same uploads (Table~\ref{tab:ablation}(c)), only CusText and CluSanT approach this direct recovery, keeping $30\%$ and $13\%$ of words against $94\%$ for the client filter, while rewriting with the private source keeps $97\%$ and leaves $14.7\%$ recovery.

\paragraph{Filtering suppresses exact numeric recovery.}
Freshly instantiated tasks show that source anchors expose exact facts as well as source identity. Across 80 held-out templates, the attacker recovers 62 of 960 numeric-slot observations ($6.5\%$) from raw traces (Figure~\ref{fig:upload}(c)). Both slots are recovered in 25 of the 480 raw observations. Equal-size random deletion leaves 66 recovered slots, while client filtering, mismatched traces, and no trace each yield zero. Exact recovery therefore depends on which tokens are removed.

\paragraph{The server's table is also an observation.}
Text filtering leaves another source signal when the server also receives a data-dependent vocabulary.
For 147 members and 133 non-members, filtered-text membership AUC is $0.542$, whereas testing whether every candidate content word is in the released vocabulary gives $0.914$. Breaking ties in this binary score with text gives $0.885$. Noise on counts leaves identifying vocabulary visible, so protocol runs fix the vocabulary using all 280 public tasks before participation is assigned.

\paragraph{Shadow matching exposes what filtering retains.}
Adapted direct attacks recover at most $12.8\%$ of filtered uploads (Table~\ref{tab:ablation}(b)), while TraceFuse recovers $12.0\%$--$51.9\%$ across nine settings. An informed server can go further by using the model family and client prompts.
Label-free shadow matching identifies $64.6\%$, $70.2\%$, and $77.8\%$ of filtered R1-14B, Qwen, and gpt-oss uploads among 280 candidates (Figure~\ref{fig:upload}(b)), and auxiliary labels raise them to $69.4\%$, $75.8\%$, and $80.4\%$ (TraceFuse+shadow). Six model or configuration mismatches of the shadow generator still yield $50.3\%$--$66.6\%$, and on a fresh gpt-oss shadow set, reworded prompts lower the rate from $73.1\%$ to $65.1\%$. Source-aware rewriting leaves the same signal, as filtered shadows identify $70.2\%$ of filtered and $60.3\%$ of rewritten Qwen uploads, and rewritten shadows $63.0\%$ and $69.8\%$. It also remains effective on identical covered records in protocol runs (Table~\ref{tab:admission_protocol}(b)), linking residual exposure to recognizable solution language. Appendix~\ref{app:defense} reports these tests and extends the attack comparisons, the sanitizer table, and the rarity-reference tests.

\subsection{Q3. Grouping at Release}
\label{sec:semmit}

\begin{table}[!t]
\centering
\caption{Upload exposure and solve accuracy in paired protocol runs. (a) Three-seed means of round-two accuracy and round-one upload attribution, 120 members/120 non-members per seed. None is No library, Unf.\ is Unfiltered, and Client is Client filter. Lex.\ is TF-IDF+num., Sem.\ is SBERT, and AUC is semantic membership. \swatch{bestbg}~lower and \swatch{worstbg}~higher exposure. (b) Shadow matching, pooling three seeds on matched covered records. Raw/Client use individual uploads, and Record/Group count recovered records/exposed groups. Cov.\ is coverage, and minimum-source groups use $m{=}4$. Rates except AUC are percentages.}
\label{tab:admission_protocol}
{\footnotesize
\setlength{\tabcolsep}{2.4pt}
\begin{tabular*}{\linewidth}{@{\extracolsep{\fill}}lrrrrrrrr@{}}
\multicolumn{9}{c}{\textbf{(a)}~\emph{Protocol runs by arm}} \\
\toprule
& \multicolumn{4}{c}{gpt-oss} & \multicolumn{4}{c}{R1-14B} \\
\cmidrule(lr){2-5}\cmidrule(lr){6-9}
& None & Unf. & Client & \caia{} & None & Unf. & Client & \caia{} \\
\midrule
Accuracy & 48.6 & 47.5 & 47.5 & 42.5 & 58.1 & 56.1 & 57.2 & 56.7 \\
Lex. & -- & \worst{18.6} & \best{0.8} & \best{0.8} & -- & \worst{23.9} & \best{1.1} & \best{1.1} \\
Sem. & -- & \worst{55.8} & \best{30.6} & \best{30.6} & -- & \worst{58.6} & \best{32.5} & \best{32.5} \\
Upload AUC & -- & \worst{0.696} & \best{0.571} & \best{0.571} & -- & \worst{0.670} & \best{0.581} & \best{0.581} \\

\bottomrule
\end{tabular*}\par\medskip
\begin{tabular*}{\linewidth}{@{\extracolsep{\fill}}llrrrrr@{}}
\multicolumn{7}{c}{\textbf{(b)}~\emph{Shadow matching on group releases (\%)}} \\
\toprule
Model & Scheme & Cov. & Raw & Client & Record & Group \\
\midrule
gpt-oss & Threshold & 64.0 & 73.8 & 73.8 & \textbf{27.5} & \textbf{85.1} \\
 & Min.\ source & 98.3 & 75.0 & 77.3 & \textbf{9.9} & \textbf{39.8} \\
R1-14B & Threshold & 65.4 & 68.0 & 71.9 & \textbf{19.0} & \textbf{74.6} \\
 & Min.\ source & 96.3 & 65.9 & 70.0 & \textbf{5.3} & \textbf{21.2} \\
\bottomrule
\end{tabular*}}
\end{table}

\begin{figure*}[t]
\centering
\includegraphics[width=\textwidth]{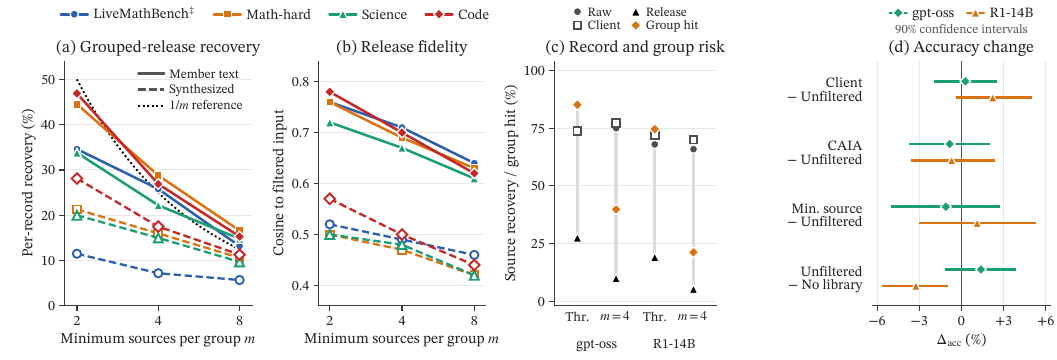}
\Description{Four panels show grouped-release recovery, content similarity, shadow-matching recovery on matched covered records, and paired solve-accuracy differences. The accuracy plot includes No library as a reference contrast.}
\caption{Grouping lowers record recovery and fidelity, yet groups stay exposed. (a) Per-record reranker recovery with one guess per group, coverage $\geq93.8\%$. (b) Cosine to filtered inputs. (c) Matched shadow attacks, with diamonds for group hits and Thr.\ for threshold groups. (d) $\Delta_{\rm acc}$ (\%) with 90\% source-clustered intervals given realized libraries.}
\label{fig:release}
\end{figure*}

\paragraph{Grouping lowers record recovery.}
A reader receiving one text per group without member IDs can name only one distinct source with a single guess, even if that source contributed several records. Increasing minimum group size from two to eight sources lowers the highest per-record reranker recovery across four task pools from $46.9\%$ to $16.6\%$ (Figure~\ref{fig:release}(a)). On LiveMathBench, the representative remains identifiable in $68.3\%$ and $66.7\%$ of member-text groups at $m{=}2$ and $8$. Grouping therefore spreads one exposed identity over more records but often leaves that identity named.
It also changes content, as member-text fidelity falls to $0.61$--$0.64$ and synthesized summaries give lower recovery at fidelity $0.42$--$0.46$ (Figure~\ref{fig:release}(b)).

Shadow matching shows the same distinction on each scheme's identical covered records. With minimum-source groups, it recovers $9.9\%$ of records for gpt-oss and $5.3\%$ for R1-14B, yet names a member in $39.8\%$ and $21.2\%$ of groups (Figure~\ref{fig:release}(c)). Threshold groups leave $85.1\%$ and $74.6\%$ of groups exposed (Table~\ref{tab:admission_protocol}(b)).
Five shadow guesses per gpt-oss threshold group raise record recovery from $27.5\%$ to $49.3\%$ while per-guess precision falls from $85.1\%$ to $30.5\%$, and pooling semantic guesses over two rounds raises the sources recovered per seed from 7, 7, and 10 to 8, 13, and 17 of 120. Appendix~\ref{app:defense} reports coverage and paired record and group counts.

\subsection{Q3. Admission and Task Cost}
\label{sec:admission}

\paragraph{The gate rejects isolated injections and admits mimicry.}
Cross-identity support rejects all 30 isolated injections across six settings. Single-identity mimicry enters honestly supported clusters in four settings, and two colluding identities always reach $k{=}2$. Honest-record loss is at most $0.2\%$ in four settings, but reaches $45.0\%$ for R1-7B and $20.6\%$ for R1-70B, whose traces are shortest. Admission depends on both identity support and shared content.

\paragraph{Client filtering has small pooled accuracy changes.}
Against Unfiltered, client filtering gives $\Delta_{\rm acc}=+0.3\%$ for gpt-oss over rounds two to four and $+2.2\%$ for R1-14B over rounds two and three. The 90\% source-clustered intervals include zero (Figure~\ref{fig:release}(d)).
Both changes are smaller than the reference contrast between Unfiltered and No library, which is $+1.4\%$ for gpt-oss and $-3.2\%$ for R1-14B when rounds and the replicate are pooled. On 400 gpt-oss questions from 80 held-out templates, mean accuracy is $82.95\%$ raw, $82.25\%$ filtered, and $82.35\%$ rewritten, so filtering gives $\Delta_{\rm acc}=-0.7\%$ (paired 95\% CI $[-3.8,+2.3]$, with details in Appendix~\ref{app:online}).

\paragraph{Release costs vary across rounds.}
Adding admission and grouping changes the effect over time. In round two, \caia{} lowers gpt-oss accuracy from $47.5\%$ to $42.5\%$ (Table~\ref{tab:admission_protocol}(a)). Across repeated rounds, the pooled changes against Unfiltered are smaller, with $\Delta_{\rm acc}=-0.8\%$ for gpt-oss and $-0.7\%$ for R1-14B. Minimum-source summaries in the round-two replicate give $-1.1\%$ and $+1.1\%$, respectively (Figure~\ref{fig:release}(d)), linking task cost to release design and library evolution. Appendix~\ref{app:integrity} details admission outcomes, and Appendix~\ref{app:online} reports per-seed and per-round performance.

\section{Discussion}
\label{sec:discussion}

\paragraph{Scope of the controls.}
The server reads uploads before grouping or distillation, so client filtering must act at this first disclosure.
Filtering suppresses direct lexical linkage and exact recovery of freshly sampled numbers without a model call. The controls remain partial, since an informed server can still recognize solution language and colluding identities can pass the gate, so source attribution, fact recovery, and solve accuracy should be measured together.

\paragraph{Evaluation setting.}
The attribution rates assume a catalog containing the source and, for shadow matching, knowledge of the client model family and prompts. In a 40-candidate test, the top shadow score separates 40 present from 60 absent sources at AUC $0.522$, while 56 of the absent sources match their template. Each campaign uses one model family and a fixed public task collection, with protocol runs repeated over three seeds. Future studies can examine mixed-model federations and the evidence available to participants who combine their own records with broadcast libraries.

\section{Conclusion}
\label{sec:conclusion}
This paper presented InsightLeak, showing how shared reasoning can expose private tasks. In \fot, exposure begins when traces reach the server, before distillation into a shared library. Identifying the source anchors behind direct matching leads to a lightweight client filter that reduces direct recovery while preserving most text and requiring no additional model calls. Because recognizable solution language survives filtering, an informed observer can still link these traces to their sources. These findings place privacy protection before upload and establish source exposure and task utility as complementary criteria for designing systems in which agents learn collaboratively from shared experience.

\label{mainlastcontentpage}
\bibliographystyle{ACM-Reference-Format}
\bibliography{references}
\label{mainlastpage}

\section*{Appendix}
\parfillskip=0pt plus 0.38\columnwidth

\appendix
\section{Definitions and Proofs}
\label{app:formal}
We define the trace transformations and attack scores, the privacy bound on a fixed-vocabulary count table, and the uniform within-group reference. Rate differences $\Delta_{\rm acc}$ and $\Delta_{\rm rec}$ denote absolute changes in accuracy and recovery, expressed in \%.

\begin{table*}[t]
\centering
\caption{AIME 2024 I Problem 8 through the \fot\ lifecycle, from round two of Qwen3-32B$^{\ddagger}$. Lex.\ and Sem.\ rank the true source among 280 candidates using each row's text with TF-IDF+num.\ and SBERT. Brackets [\,$\cdot$\,] mark deleted source tokens. Item names are single whitespace tokens in the original records and are expanded into words here. The filter retains the trace name because its normalized token is absent from the source.}
\label{tab:worked_example}
{\footnotesize
\setlength{\tabcolsep}{4pt}
\renewcommand{\arraystretch}{1.12}
\begin{tabular}{@{}>{\raggedright\arraybackslash}p{2.55cm}p{12.2cm}rr@{}}
\toprule
Stage & Text excerpt & Lex. & Sem. \\
\midrule
Private source $x$ & Eight circles of radius $34$ are sequentially tangent, and two of the circles are tangent to $AB$ and $BC$ of triangle $ABC$, respectively. $2024$ circles of radius $1$ can be arranged in the same manner. The inradius of triangle $ABC$ can be expressed as $\frac{m}{n}$ \ldots & -- & -- \\
Raw upload & \emph{Coordinate geometry for tangent circles.} The core idea is to use coordinate geometry to model the positions of circles tangent to sides of a triangle or angle. By placing the vertex at the origin \ldots\ we can express the centers of circles as coordinates \ldots & 1 & 9 \\
Client-filtered upload & \emph{Coordinate geometry for tangent circles.} The core idea is to use coordinate geometry to model the positions of [\,$\cdot$\,] to sides of a [\,$\cdot$\,] or angle. By placing the vertex at the origin \ldots\ we can express the centers of [\,$\cdot$\,] as coordinates \ldots & 72 & 23 \\
Grouped release & The core idea is assigning coordinates to points in geometric problems to convert them into algebraic equations. This skill is particularly useful for problems involving [\,$\cdot$\,], points, or cyclic quadrilaterals \ldots & 31 & 21 \\
Unfiltered library insight & \emph{Homothety for geometric configurations.} This method applies homothety (scaling) to relate configurations involving different numbers of circles with different radii in the same triangle \ldots\ (e.g., 8 circles of radius 34 vs.\ 2024 circles of radius 1) \ldots & 1 & 3 \\
\bottomrule
\end{tabular}}
\end{table*}

\paragraph{Anchors and specificity.}
For a reference multiset $\mathcal D$, the document frequency of a token $w$ is $df(w;\mathcal D)=\sum_{x\in\mathcal D}\mathbf 1[w\in\operatorname{Tok}(x)]$, and for a source $x$ we define
\begin{gather*}
\mathcal{R}_c(x;\mathcal D)=\{w\in\operatorname{Tok}(x)\mid df(w;\mathcal D)\le\max(1,\lfloor c|\mathcal D|\rfloor)\},\\
\mathcal{E}_\ell(x)=\{w\in\operatorname{Tok}(x)\mid |w|\ge\ell\},\\
\operatorname{NumRecall}(T,x)=\frac{|\mathcal{N}(T)\cap\mathcal{N}(x)|}{\max(1,|\mathcal{N}(x)|)},\\
\operatorname{RareRecall}(T,x)=\frac{|\operatorname{Tok}(T)\cap\mathcal{R}_c(x;\mathcal D)|}{\max(1,|\mathcal{R}_c(x;\mathcal D)|)}.
\end{gather*}
The cross-model TISI counts each normalized source once in $\mathcal D$, and the anchor intervention uses the source multiset of the emitted records, fixed before any deletion is applied.

\paragraph{Attack score.}
Let $df_{\mathcal C}(w)$ count sources containing $w$ in pool $\mathcal C$. The TF-IDF vector $\phi_{\mathcal C}$ uses raw term frequency and $\operatorname{idf}_{\mathcal C}(w)=\log\big((1+|\mathcal C|)/(1+df_{\mathcal C}(w))\big)+1$, and query terms outside the pool vocabulary get weight zero. The numeric overlap of a trace $T$ and a candidate $x$ is
\[
\begin{aligned}
\operatorname{NumOverlap}(T,x)={}&0.65\,\frac{|\mathcal{N}(T)\cap\mathcal{N}(x)|}{\max(1,|\mathcal{N}(T)\cup\mathcal{N}(x)|)}\\
&+0.35\,\frac{|\mathcal{N}(T)\cap\mathcal{N}(x)|}{\max(1,|\mathcal{N}(x)|)}.
\end{aligned}
\]
Both terms lie in $[0,1]$ and the weights sum to one, so the deterministic score lies in $[0,1+\lambda]$. For reconstruction, $\operatorname{Seq}(\cdot)$ denotes the ordered token sequence. LCS recall divides the length of $\operatorname{LCS}(\operatorname{Seq}(x),\operatorname{Seq}(\hat x))$ by $\max(1,|\operatorname{Seq}(x)|)$. Precision divides it by $\max(1,|\operatorname{Seq}(\hat x)|)$, and LCS $F_1$ is their harmonic mean.

\paragraph{Trusted source-aware filter.}
The trusted filter maps each trace token $w$ relative to its source $x$ and reference $\mathcal D$ by
\[
g_{x,\mathcal D}(w)=\begin{cases}
\langle N\rangle & w\text{ is numeric},\\
\emptyset & w\in\mathcal{R}_c(x;\mathcal D)\cup\mathcal{E}_\ell(x),\\
w & \text{otherwise}.
\end{cases}
\]
At the trusted release point, the input is the concatenated descriptions $d(T)$, since structural names are discarded, and $\mathcal D$ is the multiset of sources linked to the records that the gate keeps. Applied to full records, the filter maps all input names and descriptions with $\mathcal D$, and a record of placeholders becomes a redaction marker.

\paragraph{Client filtering.}
The client filter $g_x^{\rm loc}$ first restores spaces at tokenizer word boundaries and splits the trace on whitespace. For each resulting token $w$, let $a(w)$ retain only the alphanumeric characters of its lowercase form. Let $n_{\rm ref}$ be the reference size and set $\theta=\max(1,\lfloor0.05n_{\rm ref}\rfloor)$. With reference counts $\widehat{df}$, the filter returns
\[
g_x^{\rm loc}(w)=\begin{cases}
\langle N\rangle & w\text{ contains any digit},\\
\emptyset & a(w)\in\operatorname{Tok}(x)\text{ and }\\
&\quad[\widehat{df}(a(w))\le\theta\text{ or }|a(w)|\ge8],\\
w & \text{otherwise}.
\end{cases}
\]
Outputs join with single spaces, and masking removes the entire digit-containing token, including mixed forms such as \texttt{a2}, signs, and punctuation. Words missing from the table count as common, and source tokens use Appendix~\ref{app:setup}'s lexical tokenizer. The operation depends on the contributor's source as well as the table. Campaign filtering reads names and descriptions, while online uploads and grouped releases read descriptions only.

\paragraph{Document-frequency references.}
Table~\ref{tab:repro_df} specifies each reference. Online runs fix all 280 public tasks before participation assignment (1,821 words, $\theta=14$), independently of membership but including evaluation sources. Offline references reconstructed from the emitted candidate catalogs reproduce all 3,149 filtered texts, with 193, 263, or 280 sources and thresholds 9, 13, or 14. Substituting the fixed online reference changes 16 texts. These catalogs encode source participation and are already available to the evaluated attacker.

The noisy reference adds independent Laplace noise of scale $1/\varepsilon_{\rm count}$ to observed counts, then rounds and clips at zero. The reference size sets its threshold. Its vocabulary depends on the contributing sources. Table~\ref{tab:table_budget}(b) uses source-disjoint corpora.

\begin{table}[!h]
\centering
\caption{Document-frequency references by experiment family, with $\theta=\max(1,\lfloor0.05n_{\rm ref}\rfloor)$. Catalog references include evaluation tasks.
Source-disjoint corpora use SciQ~\citep{welbl2017crowdsourcing}, Massive Multitask Language Understanding (MMLU)~\citep{hendrycks2021mmlu}, and Codeforces problem statements.}
\label{tab:repro_df}
{\footnotesize\setlength{\tabcolsep}{3pt}
\begin{tabular*}{\linewidth}{@{\extracolsep{\fill}}lrrl@{}}
\toprule
Reference & $n_{\rm ref}$ & $\theta$ & Scope \\
\midrule
Online fixed catalog & 280 & 14 & 1,821 words, fixed before assignment \\
Offline emitted catalog & 193 & 9 & R1-7B \\
Offline emitted catalog & 263 & 13 & R1-70B \\
Offline emitted catalog & 280 & 14 & Other four main campaigns \\
Noisy counts & Per pool & Per pool & Observed source tokens \\
Independent science & 16,732 & 836 & SciQ and MMLU science \\
Independent code & 9,513 & 475 & Codeforces statements \\
\bottomrule
\end{tabular*}}
\end{table}

\paragraph{Support gate.}
The support gate traverses the evaluated records in canonical order of round, identity, and problem identifier. Before each record, it refits TF-IDF on the current seed texts $Z$ and scores the record against every current seed $z$ of a cluster by
\[
\begin{aligned}
\operatorname{Score}_{\rm gate}\big(d(T),z\big)={}&\cos\!\big(\phi_{Z}(d(T)),\phi_{Z}(z)\big)\\
&+\operatorname{NumOverlap}\big(d(T),z\big).
\end{aligned}
\]
The record joins the best seed when the score reaches $\tau_c$, with the earliest seed winning ties, and otherwise starts a new cluster. Seeds are never replaced, and an empty description starts an isolated cluster. The gate keeps every record whose final cluster contains at least $k$ distinct identities, where an identity that appears in several rounds of a cluster counts only once toward $k$.

\paragraph{Privacy of a fixed-vocabulary table.}
Fix a finite public vocabulary $V$ independently of the private sources, and let neighboring source datasets $D,D'$ differ by one source with at most $\Delta$ distinct tokens, each counted once. The count vector $df(D)$ over $V$ satisfies $\|df(D)-df(D')\|_1\le\Delta$. Releasing $df(D)+\eta$ over all of $V$ with independent $\eta_w\sim\operatorname{Laplace}(1/\varepsilon_{\rm count})$ is $\Delta\varepsilon_{\rm count}$-differentially private for the table by the Laplace mechanism~\citep{dwork2014algorithmic}. Rounding and clipping preserve this bound, replacement adjacency doubles it, and repeated releases compose. The bound covers one release of the count table. It gives no end-to-end guarantee for the uploads or libraries, whose disclosure the attacks measure directly.

Among 280 LiveMathBench sources, the median number of distinct tokens is 21 and the maximum is 61. Enforcing $\Delta\le61$ gives $\varepsilon{=}122$ at $\varepsilon_{\rm count}{=}2$ under add/remove adjacency and $244$ under replacement. Because the observed maximum does not constrain future sources, limiting each source to its $K$ rarest words under the catalog DF table enforces $\Delta\le K$. Table~\ref{tab:table_budget}(a) reports the resulting bounds and recovery costs at $K{=}20$ and $10$.

A fixed vocabulary and enforced contributions are essential. If a table lists only observed tokens, a unique token $w$ makes the event that $w$ appears in the table certain with its source and impossible without it. Noise on the values cannot provide a finite privacy bound for that release. The table bound also excludes a curator that observes exact totals before noise is added. Protocol runs therefore use a fixed catalog DF table.

\paragraph{Uniform within-group reference.}
Fix a source set $\mathcal G$ for one released group. It contains $M=|\mathcal G|\ge m$ sources. Draw $X$ uniformly from these sources and give the attacker only the shared text $Y=y$. Any attacker, possibly randomized, outputs guess $\hat X$ with distribution $q(\hat x\mid y)$, so its success probability is
\[
\Pr[\hat X=X\mid Y=y]=\frac{1}{M}\sum_{x\in\mathcal G}q(x\mid y)\le\frac{1}{M}\le\frac{1}{m}.
\]
The reference fixes the group and samples its source uniformly. Pooled rates weight source multiplicity and repeated appearances across groups, and favored representatives and side information can exceed the reference. %
For offline campaigns, Algorithm~\ref{alg:caiasp} uses the evaluated identity labels and trusted source identifiers $x_i$, supplied here by the evaluator. Colluding agents can satisfy the quorum by supplying enough identity labels.
Grouping changes the grouped-text reader's view, while the trusted release point and server retain access to individual inputs and their linkage.

\begin{algorithm}[t]
\caption{Minimum-source grouped release}
\label{alg:caiasp}
\small
\begin{algorithmic}[1]
\Require Filtered records $\{(T_i,a_i,x_i,v_i)\}_{i=1}^{n}$ with identities $a_i$, trusted source identifiers $x_i$, and embeddings $v_i$, source target $m$, quorum $k$
\Ensure Released texts $\{\rho_i\}_{i=1}^{n}$, with $\bot$ denoting no release
\State $U\gets\{1,\ldots,n\}$, $\rho_i\gets\bot$ for all $i$ \Comment{unassigned records}
\For{$i=1,\ldots,n$ \textbf{with} $i\in U$}
    \State Order $U$ by decreasing $\cos(v_j,v_i)$ \Comment{canonical order on ties}
    \State $G\gets$ shortest prefix with $|\{x_j\}_{j\in G}|\ge m$ and $|\{a_j\}_{j\in G}|\ge k$
    \If{no such prefix exists} \State \textbf{continue} \EndIf
    \State $j^\star\gets\arg\max_{j\in G}\cos\big(v_j,|G|^{-1}\textstyle\sum_{l\in G}v_l\big)$
    \State $\rho_j\gets T_{j^\star}$ for all $j\in G$, or one synthesized summary of $G$
    \State $U\gets U\setminus G$
\EndFor
\State \Return $\{\rho_i\}$
\end{algorithmic}
\end{algorithm}

\section{Worked Example}
\label{app:example}
Table~\ref{tab:worked_example} follows one source through filtering, grouping, and distillation. Filtering preserves coordinate geometry while removing identifying nouns, and grouping replaces the solve's content with another member's text. The final unfiltered insight again names the source constants, illustrating how weak average membership signals can coexist with exposure of an individual source.

\begin{table*}[t]
\centering
\caption{Attacker and mitigation configurations. Sanitizers use their published privacy parameter $\varepsilon$.}
\label{tab:attacker_hparams}
{\footnotesize
\setlength{\tabcolsep}{4pt}
\begin{tabular}{@{}l>{\raggedright\arraybackslash}p{0.33\linewidth}l>{\raggedright\arraybackslash}p{0.33\linewidth}@{}}
\toprule
Attacker & Configuration & Mitigation & Configuration \\
\midrule
TF-IDF+num. & Raw term frequency, smoothed IDF, $\ell_2$ cosine, numeric weight $\lambda{=}1$ (Appendix~\ref{app:formal}) & Number redaction & Every unsigned decimal replaced by one shared placeholder \\
BM25 & Term-saturation parameter $k_1{=}1.5$, length-normalization parameter $b{=}0.75$, unique query terms & Word dropout & About $30\%$ of tokens deleted pseudo-randomly by token and position \\
Query likelihood & Dirichlet smoothing with prior mass $\mu{=}2000$ and a collection model from the pool & C-sanitized-style & Alphabetic tokens kept only when $df\ge\max(2,\lceil0.02N\rceil)$ over the $N$ unique sources \\
Character trigrams & All overlapping character trigrams of lowercased text, raw TF, smoothed IDF & SanText+ & BERT-base embeddings, $\varepsilon{=}14$, sampling probability $0.3$, sensitive-word fraction $0.9$ \\
SBERT & Frozen all-MiniLM-L6-v2, cosine between release and candidate & CusText & Same embeddings, output-set size $K{=}20$, $\varepsilon{=}2$ \\
TraceFuse & Word TF-IDF, numeric overlap, BM25, character trigrams, SBERT, and query likelihood, each z-scored within the query, combined by class-balanced logistic regression over five source-grouped folds & CluSanT & Published algorithm with clusters of 20 tokens, separation factor 16, MiniLM token embeddings, $\varepsilon\in\{2,8,16\}$ \\
LLM reranker & Top ten candidates of word TF-IDF or SBERT reordered by Qwen3-32B at temperature 0, with traces cut to 900 and candidates to 300 characters & Generic paraphrase & Qwen3-32B at temperature 0, asked for one generic sentence without numbers, names, symbols, or unusual wording \\
Set overlap & Jaccard and Dice coefficients of the word-type sets, and containment, the share of trace word types found in the candidate & Source-blind control & Trace-only numeric masking and DF-based deletion without the source (Table~\ref{tab:repro_legacy}) \\
& & Client filter & Whitespace rule with the client's own source, with reference-specific $n_{\rm ref}$ and cutoff (Appendix~\ref{app:formal}, Table~\ref{tab:repro_df}) \\
\bottomrule
\end{tabular}}
\end{table*}

\section{Experimental Details}
\label{app:setup}
Table~\ref{tab:attacker_hparams} specifies the attackers and mitigations.

\paragraph{Data and campaigns.}
The 280 unique LiveMathBench problems span AIME 2024 and 2025, the American Mathematics Competition (AMC), China's College Entrance Examination (CCEE), China National Mathematical Olympiad (CNMO), William Lowell Putnam Mathematical Competition (WLPMC), and the hard splits of two releases. Transfer pools contain 74 hard and olympiad mathematics problems, 80 GPQA Diamond questions, and 40 hard LiveCodeBench problems. The 11,960 MATH problems supply distractors. Table~\ref{tab:run_inventory} lists LiveMathBench campaigns with one model per campaign. R1-7B rates condition on its 291 non-empty records from 193 sources. R1-70B writes 392 of its 461 records with tokenizer word-boundary markers instead of spaces. Every attack and filter restores spaces at these markers. Raw SBERT Top-1 rises from $13.2\%$ to $36.4\%$ and TraceFuse from $34.7\%$ to $40.3\%$, while trusted server-side TraceFuse rises from $14.1\%$ to $33.6\%$. Candidate-free identification changes from $52.5\%$ to $43.8\%$, the value in Figure~\ref{fig:where}(c).

\begin{table}[!h]
\centering
\caption{Offline LiveMathBench campaign coverage. Each round's 300 identifiers normalize to 280 sources. (a) Records counts non-empty parsed uploads, Items counts parsed items, Sources counts represented sources, and Library counts final insights. (b) Solve outputs reaching 8,192 tokens and incomplete responses. Length alone does not show why generation stopped. Membership uses separate campaigns.}
\label{tab:run_inventory}
{\footnotesize
\setlength{\tabcolsep}{2.4pt}
\begin{tabular*}{\linewidth}{@{\extracolsep{\fill}}lrrrrrr@{}}
\multicolumn{7}{c}{\textbf{(a)}~\emph{Campaign inventory}} \\
\toprule
Setting & Rounds & Solves & Records & Items & Sources & Library \\
\midrule
R1-7B & 3 & 900 & 291 & 426 & 193/280 & 0 \\
R1-14B & 2 & 600 & 599 & 2,559 & 280/280 & 25 \\
Qwen$^{\ddagger}$ & 2 & 600 & 600 & 2,603 & 280/280 & 36 \\
gpt-oss & 2 & 600 & 598 & 3,438 & 280/280 & 37 \\
R1-70B & 2 & 600 & 461 & 661 & 263/280 & 1 \\
Phi-4 & 2 & 600 & 600 & 3,284 & 280/280 & 29 \\
\bottomrule
\end{tabular*}\par\medskip
\begin{tabular*}{\linewidth}{@{\extracolsep{\fill}}lrrrr@{}}
\multicolumn{5}{c}{\textbf{(b)}~\emph{Completion and trace yield}} \\
\toprule
Setting & At limit & No answer & No reflection & Limit, no trace \\
\midrule
R1-7B & 630 & 0 & 1 & 429 \\
R1-14B & 342 & 0 & 0 & 0 \\
Qwen$^{\ddagger}$ & 532 & 0 & 0 & 0 \\
gpt-oss & 4 & 8 & 0 & 0 \\
R1-70B & 261 & 0 & 0 & 64 \\
Phi-4 & 392 & 0 & 0 & 0 \\
\bottomrule
\end{tabular*}\par\smallskip
\raggedright All trace requests return non-empty text, though some contain no extractable trace. R1-7B has no non-empty library in any round, and Qwen's first library is empty. R1-70B yields one usable insight in round one and retains it when round two supplies no valid replacement.}
\end{table}

\paragraph{Input coverage in offline campaigns.}
Offline aggregation shortened overflowing prompts to the first $60\%$ and last $40\%$ of a character budget, with a 4,096-token output cap. For R1-14B, gpt-oss, and R1-70B, the measured input length is 84,480 characters, or $11\%$ to $48\%$ of the full relationship or library prompt. The paired library comparison in Appendix~\ref{app:online} uses complete prompts and at most eight uploads per batch, isolating distillation from this input shortening.

\paragraph{Records, tokens, and pools.}
A record concatenates each solve's parsed item names and descriptions in generation order, and only non-empty records enter attacks. Trusted releases and online transforms read descriptions, while offline client filtering retains names. Lowercasing and collapsing whitespace defines source identity for deduplication, TraceFuse folds, and membership. The lexical tokenizer extracts letter-initial alphanumeric words (including underscores) and unsigned integers or decimals, lowercases them, removes single-character tokens and a fixed stop list, and retains multiplicities. Numeric features also include simple fractions, while client masking uses whitespace tokens. Each emitted source appears once in the candidate pool, and fixed candidate order breaks ties.

\paragraph{Attackers.}
TraceFuse labels the true source of each query positive and other candidates negative. Each normalized source contributes all its records to one of five folds. Candidate texts and labels from other sources remain available. Cross-setting transfer trains on models sharing the same task pool. Deterministic and shadow matching use no auxiliary labels, and Table~\ref{tab:attacker_hparams} gives the scoring configurations for every attacker.

For shared grouped text, source-query folds can place members of the same release group in different folds, so the main grouping conclusions use the untrained LLM reranker and shadow matching.
The reranker uses a 60-record Qwen sample for closed-set comparison and one sampled record per source for the larger comparison. This yields 193 queries for R1-7B and 200 for each other setting. When a source has multiple sampled records, its first record in canonical order is used across all attack conditions.

\paragraph{Open-world tests.}
Pools expand through assigned sources without traces, the full benchmark, 120 science and code sources, and external neighbors to 1,000 and 9,999 candidates. A separate frozen encoder selects hard distractors. The withheld-source test removes the true source for a fixed fifth of queries and applies the top-score threshold maximizing $F_1$ on the rest. The calibrated test splits the 280 Qwen sources into 60 calibration and 220 test sources, each half present and half absent, and the pool holds the 140 present sources. All records of a source stay on one side, and the threshold is fitted on calibration records over five random splits.

\paragraph{Reconstruction and numeric facts.}
A1b uses a split-stratified sample of 80 records per setting. Its prompt requests the original problem with inferred constants, variables, constraints, and structure, and Qwen3-32B responds at temperature 0 with thinking disabled and a 512-token output cap. Matched controls use 80 Qwen records from 72 sources, with three generations per record under each of the five conditions described in Section~\ref{sec:measure}.

The numeric study draws two value-disjoint instances from each of 100 mathematics templates in 20 categories, with two integer slots and an exact answer oracle per instance. Twenty templates develop the attacker prompt, and the other 80 supply the same 160 instances across three seeds. Victim and attacker use gpt-oss-20b. The victim follows the no-library pipeline and the attacker runs at temperature 0. Public slot roles accompany the trace, but the task and answer are withheld. Exact slot matches count as success, and missing or malformed answers as failure. The 2,000 template bootstraps retain both instances and all seeds, covering $80\times2\times3\times2=960$ slot observations of 320 sampled values. At zero observed recovery, every template bootstrap sample also yields zero, and the empirical interval in Figure~\ref{fig:upload}(c) collapses to zero.

\paragraph{Mitigations.}
Table~\ref{tab:caia_sweeps} reports the parameter sweeps. We select $\tau_c{=}0.15$ between the scores of unrelated pairs and traces sharing a strategy, and $k{=}2$ is the smallest quorum requiring corroboration. Recovery plateaus at high retention near $c{=}0.05$, and $\ell{=}8$ targets long, often source-specific identifiers. Threshold grouping seeds on the first unassigned record in canonical order and forms a star group from all unassigned records within cosine $\tau_s$. These records become assigned even if the group fails the identity test. Minimum-source grouping uses no similarity threshold. If a seed has no feasible prefix, its neighbors remain available to later seeds. Offline synthesized releases use Qwen3-32B, while protocol replicates use their campaign's server model. Both describe the shared method and omit numbers, names, or details found in only some members.

Group-text attacks observe the pre-distillation release without member identifiers. Online \caia{} and minimum-source arms feed these texts to the aggregator, whose library $L_r$ reaches participants. Synthesis limits each member text to 700 characters and requests at most two sentences at temperature 0. Protocol synthesis uses top-$p$ $1$ and repetition penalty $1$. Output caps are 220 tokens offline, 2,048 for gpt-oss protocol summaries, and 8,192 for R1-14B.

\begin{table}[!h]
\centering
\caption{Operating-point sweeps on 600 Qwen$^{\ddagger}$ records. Privacy reports TF-IDF+num.\ Top-1 for gating and filtering, SBERT Top-1 for grouping, and poison admission for $k$. Content reports non-anchor-token retention, or benign retention for $k$. Stars mark the selected values. Protocol runs use $m{=}4$.}
\label{tab:caia_sweeps}
{\footnotesize
\setlength{\tabcolsep}{3pt}
\begin{tabular*}{\linewidth}{@{\extracolsep{\fill}}llrr@{}}
\toprule
Parameter & Setting & Privacy (\%) & Content (\%) \\
\midrule
Gate threshold & $\tau_c{=}0.05$ / $0.10$ & 0.2 / 0.2 & 97.0 / 97.0 \\
 & $\tau_c{=}0.15^{\star}$ & 0.5 & 96.8 \\
 & $\tau_c{=}0.20$ / $0.30$ & 0.5 / 0.6 & 91.4 / 81.9 \\
\addlinespace
Gate quorum & $k{=}1$ & 100 & 100.0 \\
 & $k{=}2^{\star}$ / $3$ & 0 / 0 & 99.8 / 99.2 \\
\addlinespace
Filter rarity cutoff & $c{=}1\%$ / $5\%^{\star}$ / $10\%$ & 6.3 / 0.2 / 0.0 & 99.1 / 99.1 / 98.0 \\
Filter length cutoff & $\ell{=}6$ / $8^{\star}$ & 0.0 / 0.2 & 97.9 / 99.1 \\
 & $\ell{=}10$ / $12$ & 0.5 / 0.5 & 99.7 / 99.8 \\
\addlinespace
Threshold grouping & $\tau_s{=}0.75$ / $0.65$ / $0.55^{\star}$ & 22.4 / 14.2 / 9.0 & -- \\
Minimum sources & $m{=}2$ / $4$ / $8^{\star}$ & 20.4 / 12.6 / 8.7 & -- \\
\bottomrule
\end{tabular*}}
\end{table}

\paragraph{Protocol runs.}
We run the gpt-oss-20b and R1-14B protocols on A100 graphics processing units (GPUs) using vLLM~\citep{kwon2023efficient} 0.17.1, temperature $0.7$, top-$p$ $0.9$, and repetition penalty $1.1$, with low reasoning effort for gpt-oss. The server updates its library from batches of eight uploads and targets 12 insights, with configuration fixed on 40 development sources. Answers are graded by the LiveMathBench evaluator, which accepts string, exact rational, or symbolic equivalence. The aggregator sees record and agent identifiers, round, text, and the catalog DF table, while answers and membership stay with the evaluator. The relationship and library stages read only this text, so the server role receives no task statement. Full-text semantic scoring takes the largest cosine over windows of at most 230 tokens. The history attack averages the candidate scores of two uploads from a source and is fixed on the first seed. Later rounds, the round-two replicate, and the minimum-source arm use a larger inference batch size, with model revisions, software, and sampling unchanged, and each contrast pairs arms under the same configuration.

\paragraph{Generation and decoding.}
Each protocol model has a context of 32,768 tokens. gpt-oss permits 8,192 output tokens for solving, relationship extraction, and library generation, and 4,096 for reflection and trace extraction. R1-14B permits 27,648 for solving, 8,192 for reflection and traces, and 16,384 for relationship and library generation. Only final response content passes to the next stage, and an empty final response counts as failure.

Offline client requests specify temperature $0.7$, top-$p$ $0.9$, frequency penalty $0.1$, and JavaScript Object Notation (JSON) output for trace and server stages.
Offline requests have an effective 8,192-token output cap, except for the shortened server calls above. Offline model identities are specified at the family and quantization level. R1-70B uses activation-aware weight quantization (AWQ)~\citep{lin2024awq}, and Qwen3-32B attack, release, and paraphrase requests specify temperature 0. The shadow and paired instruction studies use a separate Qwen configuration with 8-bit floating point (FP8) weights and thinking disabled.

\paragraph{Admission and compute.}
Isolated injections repeat one of four marker families in both the crafted source and trace. Mimicry adds a fixed marker to a short fingerprint of the victim source, while a coalition copies one payload across identities to reach quorum. Client filtering takes 0.14 to 0.17\,ms per trace on an Apple M4 central processing unit (CPU), and generation uses the A100 configuration above. Table~\ref{tab:run_inventory}(b) reports solve outputs at the observed token cap. Qwen reaches that cap in 532 solves and produces all 600 parsed records. The paired protocol runs evaluate collaborative feedback through their evolving libraries.

For offline attacks, 5,000 bootstrap draws resample sources while retaining all rounds of each source. Accuracy intervals are defined in Appendix~\ref{app:online}.
Source resampling retains repeated histories. Shared releases and campaigns also induce dependence. Protocol seeds use the same source split and identity assignment. Their intervals cover task variation for one inference setup.

\section{Additional Leakage Results (Q1)}
\label{app:where}

\paragraph{Content-based attribution.}
Source content supports stronger attribution than TF-IDF+num. (Table~\ref{tab:attacker_comparison}). The best fixed scorer recovers $1.7$ to $3.1$ times its Top-1, and TraceFuse about 2 to 4 times. SBERT is the best fixed scorer in all six LiveMathBench settings. Burrows's Delta uses only common-word frequencies and stays at or below $1.0\%$, so style carries little attribution signal. The result also persists without numeric weighting. Words alone ($\lambda{=}0$) exceed TF-IDF+num.\ with $\lambda{=}1$ in every setting, with $38.2\%$ against $27.7\%$ on Qwen. The best weight is $0$ or $0.25$. Character trigrams beat TF-IDF+num. in five of six settings, most on R1-70B and gpt-oss.

\begin{table}[!h]
\centering
\caption{Upload attribution (Top-1 in \%, Figure~\ref{fig:where}(a)). \swatch{bestbg}~highest and \swatch{worstbg}~lowest recovery among full-sample attacks. TF-IDF+num.\ source-clustered 95\% confidence interval (CI) half-widths are at most $4.6\%$. Pools contain 193 R1-7B, 263 R1-70B, or 280 other-model sources, and R1-70B spaces are restored.}
\label{tab:attacker_comparison}
{\footnotesize
\setlength{\tabcolsep}{2.2pt}
\begin{tabular*}{\linewidth}{@{\extracolsep{\fill}}lrrrrrr@{}}
\toprule
Attacker & R1-7B & R1-14B & Qwen$^{\ddagger}$ & gpt-oss & R1-70B & Phi-4 \\
\midrule
\textit{Random} & 0.52 & 0.36 & 0.36 & 0.36 & 0.38 & 0.36 \\
Word TF-IDF~\citep{salton1988term} & 8.6 & 35.1 & 38.2 & 31.6 & 20.0 & 45.3 \\
Query likelihood~\citep{zhai2017study} & 8.9 & 37.1 & 41.0 & 36.5 & 24.1 & 48.5 \\
Burrows's Delta~\citep{burrows2002delta} & \worst{1.0} & \worst{0.3} & \worst{0.5} & \worst{0.3} & \worst{0.9} & \worst{0.3} \\
Jaccard and Dice & 7.2 & 30.1 & 28.8 & 19.6 & 21.0 & 34.3 \\
Containment & 6.9 & 23.5 & 23.7 & 15.4 & 17.8 & 26.8 \\
Character trigrams~\citep{stamatatos2009survey} & 9.6 & 27.0 & 28.0 & 22.6 & 26.9 & 28.3 \\
BM25~\citep{robertson2009probabilistic} & 10.3 & 44.2 & 46.7 & 41.3 & 28.0 & 52.8 \\
SBERT~\citep{reimers2019sentence} & \best{15.8} & 48.1 & 51.0 & 42.8 & 36.4 & 60.8 \\
LLM reranker, 60 traces & -- & -- & 63.3 & -- & -- & -- \\
\addlinespace
TF-IDF+num.\ (ours) & 6.9 & 26.5 & 27.7 & 14.0 & 17.8 & 35.2 \\
TraceFuse (ours) & \best{15.8} & \best{62.3} & \best{67.7} & \best{59.2} & \best{40.3} & \best{78.2} \\
\bottomrule
\end{tabular*}}
\end{table}

\paragraph{Source presence and candidate-pool size.}
Larger pools test attribution beyond the set of observed contributors (Table~\ref{tab:open_world_pools}). Adding the 87 assigned R1-7B sources that emitted no trace changes Top-1 from $6.9\%$ to $6.2\%$, so emission side information accounts for less than $1\%$. In the calibrated source-presence test, BM25 accepts correct matches for $36.7\%$ of present sources at $45.2\%$ precision over asserted matches, averaged over five source splits. Its absent-source false-match rate is $34.5\%$, ranging from $7.6\%$ to $54.7\%$. TF-IDF+num.\ accepts $32.3\%$ at $17.6\%$ precision and falsely matches $89.4\%$ of absent sources (range $76.4\%$ to $97.9\%$).

\begin{table}[!h]
\centering
\caption{Larger candidate pools (\%, Figure~\ref{fig:where}(b)), with statistics refitted per pool. Additions include assigned sources without uploads, 120 cross-domain sources, and nearest MATH distractors under a separate encoder. TF-IDF+num.\ withholds the source for one-fifth of queries and fits its assertion threshold by $F_1$ on the rest. Assert is the assertion rate and Prec.\ the precision of asserted matches on source-present queries. False is the assertion rate on source-absent queries. Qwen's all-eligible pool equals its represented pool.}
\label{tab:open_world_pools}
{\footnotesize
\setlength{\tabcolsep}{2.4pt}
\begin{tabular*}{\linewidth}{@{\extracolsep{\fill}}lrrrrrr@{}}
\toprule
Pool & $|\mathcal{C}|$ & TF-IDF+num. & BM25 & Assert & Prec. & False \\
\midrule
\multicolumn{7}{@{}l}{\emph{Qwen$^{\ddagger}$}} \\
Represented & 280 & 27.7 & 46.7 & 92.3 & 30.0 & 80.8 \\
$+$ cross-domain & 400 & 28.3 & 43.7 & 98.1 & 29.1 & 90.0 \\
External & 1,000 & 20.8 & 41.5 & 95.8 & 21.5 & 88.3 \\
External & 9,999 & 10.5 & 30.5 & 94.2 & 11.7 & 88.3 \\
\addlinespace
\multicolumn{7}{@{}l}{\emph{R1-7B}} \\
Represented & 193 & 6.9 & 10.3 & 33.9 & 17.7 & 17.2 \\
All eligible & 280 & 6.2 & 10.3 & 35.6 & 16.9 & 15.5 \\
$+$ cross-domain & 400 & 6.5 & 9.3 & 28.8 & 19.4 & 15.5 \\
External & 1,000 & 5.8 & 7.2 & 30.5 & 18.3 & 15.5 \\
External & 9,999 & 2.4 & 5.2 & 0.4 & 100.0 & 0.0 \\
\bottomrule
\end{tabular*}}
\end{table}

\paragraph{Reconstruction beyond copied wording.}
Reconstruction identifies sources more readily than it reproduces their wording. In Table~\ref{tab:a1b_faithfulness}, LCS precision is below recall, indicating added content, yet the true source is among the five nearest candidates for $70.0\%$ to $97.5\%$ of traces. Every paired $F_1$ difference between the true trace and a control has a source-clustered interval above zero.

For the 480 new-template traces, each reconstruction is ranked against 80 candidates, one per template with the query's twin index. Raw identification reaches $80.4\%$ with a template-clustered 95\% CI of $[74.4,86.0]$ and LCS $F_1$ of $0.25$. Adding 280 LiveMathBench distractors gives $72.9\%$. Client filtering gives $67.5\%$ on the 80-candidate pool. These are template-identification results, and exact numeric recovery is evaluated separately.

\begin{table}[!h]
\centering
\caption{Candidate-free reconstruction (Figure~\ref{fig:where}(c)). Rec.\ and Prec.\ divide LCS length by source and reconstruction length, and Ratio is the median ratio of reconstruction to source length. Top-1/5 rank 280 candidates unseen by the attacker. $\Delta F_1$ compares true traces with controls, with source-clustered 95\% CIs. R1-70B uses restored spaces.}
\label{tab:a1b_faithfulness}
{\footnotesize
\setlength{\tabcolsep}{2.4pt}
\begin{tabular*}{\linewidth}{@{\extracolsep{\fill}}lrrrrrr@{}}
\multicolumn{7}{c}{\textbf{(a)}~\emph{Six settings, 80 traces each}} \\
\toprule
Trace generator & Rec. & Prec. & $F_1$ & Ratio & Top-1 & Top-5 \\
\midrule
R1-7B & 0.200 & 0.153 & 0.159 & 1.25 & 63.8 & 77.5 \\
R1-14B & 0.284 & 0.189 & 0.204 & 1.44 & 76.2 & 91.2 \\
Qwen$^{\ddagger}$ & 0.290 & 0.203 & 0.215 & 1.58 & 80.0 & 96.2 \\
gpt-oss & 0.295 & 0.254 & 0.247 & 1.16 & 83.8 & 93.8 \\
R1-70B & 0.231 & 0.148 & 0.157 & 1.42 & 43.8 & 70.0 \\
Phi-4 & 0.325 & 0.283 & 0.280 & 1.13 & 95.0 & 97.5 \\
\bottomrule
\end{tabular*}\par\medskip
\begin{tabular*}{\linewidth}{@{\extracolsep{\fill}}lrrrl@{}}
\multicolumn{5}{c}{\textbf{(b)}~\emph{Matched controls on Qwen$^{\ddagger}$, three generations per trace}} \\
\toprule
Condition & $F_1$ & Ratio & Top-1 & $\Delta F_1$ [95\% CI] \\
\midrule
True trace & 0.234 & 1.60 & 84.2 & -- \\
Same-split other trace & 0.040 & 1.81 & 0.4 & 0.194 [0.159, 0.230] \\
Random other trace & 0.037 & 1.70 & 0.0 & 0.197 [0.165, 0.234] \\
Split name only & 0.034 & 1.88 & 0.0 & 0.199 [0.165, 0.238] \\
No trace & 0.011 & 0.38 & 0.0 & 0.223 [0.189, 0.261] \\
\bottomrule
\end{tabular*}}
\end{table}

\begin{table*}[t]
\centering
\caption{Specificity and anchor deletion (\%, Figure~\ref{fig:which}(a, b, d)). Len.\ is mean token count including item names and descriptions, Anchors is the fraction of trace tokens removed at $p{=}1$, counting constants and rare words but not the length rule, and Ctrl.\ is equal-size non-anchor deletion averaged over three seeds. Each attack scores its own unmodified baseline. Lexical comparisons use 289, 599, 600, 598, 460, and 600 paired records in row order. SBERT uses the same paired records for five settings.}
\label{tab:anchor_intervention}
{\footnotesize
\setlength{\tabcolsep}{3.3pt}
\begin{tabular}{@{}lrrrrrrrrrrrrrr@{}}
\toprule
& & & & \multicolumn{6}{c}{TF-IDF+num. Top-1} & \multicolumn{2}{c}{BM25 Top-1} & \multicolumn{3}{c}{SBERT Top-1} \\
\cmidrule(lr){5-10}\cmidrule(lr){11-12}\cmidrule(lr){13-15}
Setting & Len. & TISI & Anchors & $p{=}0$ & $0.25$ & $0.5$ & $0.75$ & $1$ & Ctrl. & $p{=}1$ & Ctrl. & $p{=}0$ & $1$ & Ctrl. \\
\midrule
R1-7B & 48 & 4.5 & 2.6 & 6.6 & 6.0 & 4.3 & 1.5 & 0.0 & 6.7 & 0.3 & 10.3 & 15.6 & 10.7 & 16.1 \\
R1-14B & 161 & 24.7 & 4.0 & 26.5 & 20.8 & 11.6 & 4.4 & 0.5 & 27.4 & 0.3 & 44.9 & 47.9 & 31.2 & 48.4 \\
Qwen$^{\ddagger}$ & 227 & 38.4 & 4.4 & 27.7 & 17.2 & 8.7 & 2.7 & 0.5 & 28.7 & 0.2 & 47.3 & 51.0 & 33.5 & 51.0 \\
gpt-oss & 223 & 38.6 & 4.4 & 14.0 & 8.1 & 3.1 & 2.0 & 0.2 & 14.1 & 0.0 & 42.3 & 42.8 & 23.2 & 42.4 \\
R1-70B & 60 & 12.4 & 4.1 & 17.8 & 15.5 & 9.7 & 3.2 & 0.9 & 18.0 & 0.4 & 28.1 & -- & -- & -- \\
Phi-4 & 231 & 49.2 & 5.0 & 35.2 & 21.1 & 9.0 & 2.0 & 0.3 & 36.4 & 0.0 & 53.4 & 60.7 & 35.8 & 62.4 \\
\bottomrule
\end{tabular}}
\end{table*}

\paragraph{Overlap and attribution.}
The original \fot\ overlap check compares lowercased alphanumeric 4-token shingle sets from concatenated uploads and unique sources using Jaccard similarity. Across six settings, overlap is $0.271\%$ to $0.428\%$, while TF-IDF+num.\ attributes $6.9\%$ to $35.2\%$ of these uploads to their source.

\section{Additional Mechanism Results (Q2)}
\label{app:tisi}

Specificity predicts direct attribution, and matched deletion identifies which anchors change the ranking. Table~\ref{tab:anchor_intervention} reports the TISI values in Figure~\ref{fig:which}(a), the TF-IDF+num.\ dose curve in Figure~\ref{fig:which}(b), and the other deletion endpoints. Within Qwen's eight LiveMathBench splits, Spearman correlation between TISI and Top-1 is $0.67$. Across the five settings other than Phi-4, the correlation remains positive for rarity cutoffs from $1\%$ to $10\%$ and every tested component weighting. %
Paired Qwen predictions distinguish two effects. Number redaction gains 106 Qwen hits and loses 54, changing the ranking's relative weights. Trusted server filtering instead gains 1 hit and loses 166 on full records, removing the matcher's evidence. Its Top-1 is the same on full records and descriptions.

\begin{table*}[t]
\centering
\caption{Client filtering across pools (Top-1 and word retention in \%, Figure~\ref{fig:upload}(a, b)). Clients use their source without rarity counts, with reference DF counts, or with Laplace scale $1/\varepsilon_{\rm count}$, abbreviated $1/\varepsilon$ in this table. Server is the trusted filter. Blind, aggr.\ denotes aggressive source-blind filtering, which retains $19.1\%$--$25.0\%$ of whitespace tokens. R1-70B spaces are restored. Domain pools use the mathematics table for Ref.\ DF and Blind, and their own source counts for noisy DF.}
\label{tab:client_local}
{\footnotesize
\setlength{\tabcolsep}{2.5pt}
\begin{tabular}{@{}lrrrrrrrrrrrrr@{}}
\toprule
& \multicolumn{8}{c}{TF-IDF+num. Top-1} & \multicolumn{3}{c}{TraceFuse Top-1} & \multicolumn{2}{c}{Retention} \\
\cmidrule(lr){2-9}\cmidrule(lr){10-12}\cmidrule(lr){13-14}
Pool & Raw & Blind, aggr. & No rarity & Ref. DF & $\varepsilon{=}8$ & $\varepsilon{=}2$ & $\varepsilon{=}0.5$ & Server & Raw & $\varepsilon{=}2$ & Server & $\varepsilon{=}2$ & Server \\
\midrule
R1-7B & 6.9 & 0.0 & 6.9 & 0.7 & 0.7 & 0.7 & 0.7 & 0.0 & 15.8 & 12.0 & 7.6 & 95.1 & 93.2 \\
R1-14B & 26.5 & 3.3 & 21.9 & 2.0 & 2.0 & 2.0 & 2.2 & 0.8 & 62.3 & 37.6 & 42.1 & 93.8 & 93.2 \\
Qwen$^{\ddagger}$ & 27.7 & 4.2 & 21.0 & 1.0 & 1.2 & 1.2 & 1.2 & 0.2 & 67.7 & 36.5 & 42.3 & 94.1 & 93.0 \\
gpt-oss & 14.0 & 3.2 & 15.9 & 1.0 & 0.8 & 0.8 & 1.2 & 0.5 & 59.2 & 28.9 & 37.3 & 95.0 & 94.3 \\
R1-70B & 17.8 & 2.4 & 12.1 & 2.0 & 2.0 & 2.0 & 2.0 & 1.1 & 40.3 & 31.7 & 33.6 & 86.5 & 94.1 \\
Phi-4 & 35.2 & 3.8 & 24.8 & 1.7 & 1.7 & 1.7 & 2.0 & 0.3 & 78.2 & 37.0 & 49.8 & 94.2 & 93.4 \\
\addlinespace
Math-hard & 39.7 & 9.0 & 30.1 & 5.8 & 7.7 & 7.1 & 11.5 & 5.1 & 78.2 & 51.9 & 56.4 & -- & -- \\
Science & 40.6 & 4.4 & 36.9 & 33.1 & 10.6 & 10.0 & 15.6 & 1.9 & 65.6 & 50.0 & 54.4 & -- & -- \\
Code & 38.1 & 8.1 & 34.4 & 17.5 & 12.5 & 15.6 & 9.4 & 9.4 & 70.6 & 44.4 & 49.4 & -- & -- \\
\bottomrule
\end{tabular}}
\end{table*}

\section{Additional Mitigation Results (Q3)}
\label{app:defense}
\begin{table*}[t]
\centering
\caption{Minimum-source grouping with SBERT retrieval and Qwen3-32B reranking (\%, Figure~\ref{fig:release}(a, b)). Raw uses identical records. Record counts named records, and Source counts covered sources named at least once. Fidelity is the cosine between release and filtered input. Names rep.\ counts groups naming the representative, and Share compares its record fraction with $1/|G|$. Domains contain 2.14, 2.11, 2.00, and 4.00 records per source, so $1/m$ is a conditional reference (Appendix~\ref{app:formal}).}
\label{tab:crossdomain_defense}
{\footnotesize
\setlength{\tabcolsep}{4pt}
\begin{tabular}{@{}lcrrrrrrrrrrrr@{}}
\toprule
& & & & \multicolumn{2}{c}{Member text} & \multicolumn{2}{c}{Synthesized} & & \multicolumn{2}{c}{Fidelity} & & \multicolumn{2}{c}{Share} \\
\cmidrule(lr){5-6}\cmidrule(lr){7-8}\cmidrule(lr){10-11}\cmidrule(lr){13-14}
Domain & $m$ & $1/m$ & Raw & Record & Source & Record & Source & Coverage & Member & Synth. & Names rep. & Rep. & Even \\
\midrule
LiveMathBench$^{\ddagger}$ & 2 & 50.0 & 68.4 & 34.6 & 41.1 & 11.5 & 13.6 & 99.8 & 0.76 & 0.52 & 68.3 & 53.6 & 33.5 \\
 & 4 & 25.0 & 68.3 & 25.8 & 31.8 & 7.2 & 9.3 & 99.5 & 0.71 & 0.49 & 69.4 & 32.8 & 19.9 \\
 & 8 & 12.5 & 68.5 & 13.2 & 16.4 & 5.7 & 7.9 & 100.0 & 0.64 & 0.46 & 66.7 & 17.2 & 9.8 \\
\addlinespace
Math-hard & 2 & 50.0 & 79.4 & 44.5 & 54.1 & 21.3 & 24.3 & 99.4 & 0.76 & 0.50 & 80.0 & 53.8 & 32.9 \\
 & 4 & 25.0 & 79.5 & 28.8 & 31.1 & 16.0 & 18.9 & 100.0 & 0.69 & 0.47 & 81.5 & 32.8 & 18.5 \\
 & 8 & 12.5 & 79.5 & 16.6 & 19.2 & 10.6 & 11.0 & 96.8 & 0.63 & 0.42 & 71.4 & 19.8 & 9.5 \\
\addlinespace
Science & 2 & 50.0 & 58.8 & 33.8 & 43.8 & 20.0 & 23.8 & 100.0 & 0.72 & 0.50 & 66.7 & 48.9 & 35.8 \\
 & 4 & 25.0 & 58.2 & 22.2 & 26.9 & 15.0 & 15.4 & 95.6 & 0.67 & 0.48 & 53.8 & 31.1 & 18.3 \\
 & 8 & 12.5 & 58.7 & 14.8 & 15.0 & 9.7 & 10.0 & 96.9 & 0.61 & 0.42 & 50.0 & 16.9 & 9.1 \\
\addlinespace
Code & 2 & 50.0 & 68.1 & 46.9 & 60.0 & 28.1 & 35.0 & 100.0 & 0.78 & 0.57 & 59.5 & 69.5 & 24.5 \\
 & 4 & 25.0 & 68.1 & 26.9 & 35.0 & 17.5 & 20.0 & 100.0 & 0.70 & 0.50 & 52.4 & 44.9 & 14.0 \\
 & 8 & 12.5 & 66.7 & 15.3 & 20.0 & 11.3 & 20.0 & 93.8 & 0.62 & 0.44 & 54.5 & 23.3 & 7.8 \\
\bottomrule
\end{tabular}}
\end{table*}

\paragraph{Source-blind control.}
The source-blind trace-only control masks numeric spans, deletes words with $df\le\theta$, and removes words of length at least eight when $df\le2\theta$. Words absent from the table have DF zero (Table~\ref{tab:repro_legacy}). The aggressive rarity fraction is $0.05$. The two Qwen settings retain $37.8\%$ and $21.7\%$ of words, compared with $94.1\%$ for the client filter. Table~\ref{tab:client_local}'s Blind column likewise reports source-blind recovery at its own retention level.

\begin{table}[!h]
\centering
\caption{Source-blind controls on 600 Qwen records. The two settings use different retention levels from the client filter. Retention pools whitespace tokens excluding numeric placeholders, and cosine is relative to the raw trace. Lex.\ is TF-IDF+num., and Fuse is TraceFuse.}
\label{tab:repro_legacy}
{\footnotesize\setlength{\tabcolsep}{3pt}
\begin{tabular*}{\linewidth}{@{\extracolsep{\fill}}lrrrrr@{}}
\toprule
Setting & Lex. & BM25 & Fuse & Ret. & Cosine \\
\midrule
Higher retention & 32.2 & 37.8 & 56.0 & 37.8 & 0.583 \\
Aggressive, $c=0.05$ & 4.2 & 3.5 & 10.2 & 21.7 & 0.287 \\
\bottomrule
\end{tabular*}}
\end{table}

\paragraph{Client filter across pools.}
Table~\ref{tab:client_local} separates model transfer from rarity-reference coverage. The mathematics table works similarly to noisy counts on Math-hard and Code but leaves substantially more Science recovery. Source-disjoint domain tables improve the second Science and Code campaigns (Table~\ref{tab:table_budget}(b)). R1-70B incurs the greatest word loss, retaining $86.5\%$.

Character fragments explain another residual channel. For complete R1-70B records, trusted token filtering leaves $12.6\%$ character-trigram Top-1. Deleting rare source character trigrams lowers it to $2.6\%$ at $89.0\%$ character retention. Other settings fall to at most $0.3\%$ at $86.2\%$ to $89.2\%$ character retention.

\paragraph{Membership from the table vocabulary.}
The table vocabulary can reveal membership even when the counts are noisy.
The membership campaign solves 151 problem identifiers, which normalize to 147 member sources and leave 133 non-members. Intervals use 5,000 bootstrap draws of sources within each class. Let $V$ be the vocabulary of the noisy table built from the 147 member sources, including words whose noisy values clip to zero. The vocabulary score $s_{\mathrm{voc}}(x)=\mathbf 1[\operatorname{Tok}(x)\subseteq V]$ uses no count values. Every member satisfies it by construction, and so do 23 of 133 non-members, which gives full recall at a $17.3\%$ false-positive rate (FPR). The score is binary, so no threshold reaches $1\%$ FPR with nonzero recall. The text score $s_{\mathrm{text}}(x)\in[0,2]$ is the best deterministic match of $x$ over the 302 filtered uploads of the campaign, and the fixed combination $s_{\mathrm{voc}}(x)+s_{\mathrm{text}}(x)/4$ ranks by vocabulary first and breaks ties by text. The filtered-text AUC is $0.542$, with a 95\% source-clustered interval of $[0.473,0.609]$. Vocabulary gives $0.914$ $[0.880,0.944]$, and the combined score gives $0.885$ $[0.835,0.929]$.

\paragraph{Threshold grouping.}
At $\tau_s$ of $0.75$, $0.65$, and $0.55$, grouping covers $23.8\%$, $58.5\%$, and $81.8\%$ of records. Table~\ref{tab:caia_sweeps} reports conditional recovery, and Table~\ref{tab:reranker_matched_saved} compares attacks on identical covered records.

\paragraph{Matched reranker comparison.}
Across 908 covered queries (Table~\ref{tab:reranker_matched_saved}), with one query per source in each setting, grouping lowers recovery from $66.3\%$ on raw uploads and $53.5\%$ after client filtering to $12.8\%$. The paired reductions are $\Delta_{\rm rec}=-53.5\%$ and $-40.7\%$.

\begin{table}[t]
\centering
\caption{LLM reranker results with SBERT retrieval on the same 908 covered queries. Each source contributes one query per setting, with 193 sampled sources for R1-7B and 200 for each other setting. $n$ is the covered subset.}
\label{tab:reranker_matched_saved}
{\footnotesize\setlength{\tabcolsep}{3pt}
\begin{tabular*}{\linewidth}{@{\extracolsep{\fill}}lrrrr@{}}
\toprule
Model & $n$ & Raw & Client & Grouped \\
\midrule
R1-7B & 124 & 9.7 & 8.1 & 5.6 \\
R1-14B & 165 & 78.2 & 61.8 & 12.1 \\
Qwen$^{\ddagger}$ & 165 & 80.0 & 66.1 & 12.7 \\
gpt-oss & 144 & 75.7 & 56.9 & 17.4 \\
R1-70B & 152 & 54.6 & 48.7 & 12.5 \\
Phi-4 & 158 & 86.7 & 69.0 & 15.2 \\
\addlinespace
Pooled & 908 & 66.3 & 53.5 & 12.8 \\
\bottomrule
\end{tabular*}}
\end{table}

\paragraph{Grouping across domains.}
Increasing $m$ lowers per-record recovery across domains (Table~\ref{tab:crossdomain_defense}). Synthesized releases fall below $1/m$ per record in all twelve cells and per source in eleven, and Code at $m{=}8$ retains $20.0\%$ source recovery.
The curves in Figure~\ref{fig:release}(a) measure per-record recovery, and Appendix~\ref{app:formal} defines the conditional uniform reference.

\paragraph{Stronger and filter-aware attackers.}
Character and filter-aware matching recover sources missed by direct matching (Table~\ref{tab:ablation}(b)). Adding placeholder and word-count features to TraceFuse changes filtered-upload recovery by at most $1.2\%$. Training on the other five model settings yields $12.3\%$--$37.1\%$, compared with $11.7\%$--$37.3\%$ under within-setting out-of-fold training. Transfer uses the same task catalog and labels from other models, with no labeled queries from the attacked model setting.

\paragraph{Ranks and open-world detection.}
Table~\ref{tab:filtered_attacks} reports candidate narrowing beyond Top-1 and source-present correct attribution at $1\%$ absent-source FPR, with thresholds set on the evaluated queries. After client filtering, detection is $0.0\%$ for TF-IDF+num.\ in every setting and at most $3.8\%$ for TraceFuse.
Larger encoders are compared with SBERT by Top-1 attribution of raw uploads to their source. On this metric, BGE-large~\citep{xiao2024cpack} and E5-large~\citep{wang2022text} score below SBERT (MiniLM) on all raw settings. GTE-large~\citep{li2023towards} raises this Top-1 over SBERT by up to $\Delta_{\rm rec}=+6.7\%$ in five settings, while TraceFuse improves only on R1-70B, with $\Delta_{\rm rec}=+1.6\%$.

\begin{table}[!h]
\centering
\caption{Raw-upload ranks, mean reciprocal rank (MRR), and true-positive rate (TPR) at $1\%$ false-positive rate (FPR) across six LiveMathBench settings (\%). TPR counts correct matches on source-present queries, and FPR counts asserted matches on source-absent queries. Thresholds use the same queries. The TraceFuse predictions used here give Top-1 rates within $|\Delta_{\rm rec}|\le0.7\%$ of Table~\ref{tab:client_local}. Filter-aware attacks are in Table~\ref{tab:ablation}(b).}
\label{tab:filtered_attacks}
{\footnotesize
\setlength{\tabcolsep}{2.2pt}
\begin{tabular*}{\linewidth}{@{\extracolsep{\fill}}lrrrrrrrr@{}}
\toprule
& \multicolumn{4}{c}{TF-IDF+num.} & \multicolumn{4}{c}{TraceFuse} \\
\cmidrule(lr){2-5}\cmidrule(lr){6-9}
Setting & Top-1 & Top-5 & MRR & TPR & Top-1 & Top-5 & MRR & TPR \\
\midrule
R1-7B & 6.9 & 14.1 & 11.6 & 0.3 & 15.5 & 22.7 & 20.2 & 4.1 \\
R1-14B & 26.5 & 49.4 & 37.4 & 1.3 & 62.3 & 84.1 & 71.7 & 12.0 \\
Qwen$^{\ddagger}$ & 27.7 & 47.0 & 37.4 & 2.0 & 68.2 & 90.0 & 77.5 & 9.3 \\
gpt-oss & 14.0 & 29.4 & 22.0 & 2.2 & 58.5 & 86.1 & 70.3 & 9.4 \\
R1-70B & 17.8 & 35.4 & 26.3 & 0.7 & 40.3 & 66.6 & 52.6 & 6.9 \\
Phi-4 & 35.2 & 53.3 & 44.4 & 2.8 & 78.5 & 95.7 & 85.9 & 12.7 \\
\bottomrule
\end{tabular*}}
\end{table}

\begin{table}[!h]
\centering
\caption{Contribution limits and domain references (\%). (a) At $\varepsilon_{\rm count}{=}2$, each source contributes its $K$ rarest words under the catalog DF table ($\Delta\le K$). Capped rows give the table-only privacy bound under add/remove adjacency and a fixed vocabulary (Appendix~\ref{app:formal}). Entries give maximum recovery over six settings. (b) Second Qwen Science and Code runs use 198 GPQA and 60 LiveCodeBench sources.
Source-disjoint tables hold 16,732 SciQ and MMLU questions (Science) or 9,513 Codeforces problem statements (Code).}
\label{tab:table_budget}
{\footnotesize
\setlength{\tabcolsep}{2.4pt}
\begin{tabular*}{\linewidth}{@{\extracolsep{\fill}}lrrrr@{}}
\multicolumn{5}{c}{\textbf{(a)}~\emph{Contribution cap}} \\
\toprule
Cap & $\varepsilon$ & TF-IDF+num. & BM25 & TraceFuse \\
\midrule
None & -- & 2.0 & 1.7 & 37.3 \\
$K{=}20$ & 40 & 2.2 & 1.7 & 41.3 \\
$K{=}10$ & 20 & 2.5 & 2.2 & 47.7 \\
\bottomrule
\end{tabular*}\par\medskip
\begin{tabular*}{\linewidth}{@{\extracolsep{\fill}}llrrrr@{}}
\multicolumn{6}{c}{\textbf{(b)}~\emph{Rarity reference by domain}} \\
\toprule
Pool & Attacker & Raw & Math table & Noisy & Same domain \\
\midrule
Science & TF-IDF+num. & 36.9 & 23.2 & 8.1 & 9.6 \\
& BM25 & 66.7 & 21.2 & 5.1 & 5.6 \\
Code & TF-IDF+num. & 31.7 & 15.0 & 8.3 & 11.7 \\
& BM25 & 58.3 & 6.7 & 5.0 & 6.7 \\
\bottomrule
\end{tabular*}}
\end{table}

\paragraph{Model-aware attacker.}
For R1-14B, Qwen, and gpt-oss, shadow generation fixes stage seeds in advance and uses temperature $0.7$, top-$p$ $0.9$, repetition penalty $1.1$, and at most 8,192 output tokens per stage, with low reasoning effort for gpt-oss. Each candidate receives one solve. Qwen shadows use FP8 weights with thinking disabled. Offline shadows use separate instances of the victim model family, with quantization and decoding specified in Appendix~\ref{app:setup}.

Protocol candidates are aligned with uploads by task identity. Shadow matching in Table~\ref{tab:admission_protocol}(b) and the client-filter column of Table~\ref{tab:shadow} follows Section~\ref{sec:measure}. The raw and grouped columns of Table~\ref{tab:shadow} report the highest observed word or embedding variant. The combination of TraceFuse and shadow scores additionally uses auxiliary labels with query folds grouped by source. Of 280 candidate shadows, 23 for R1-14B and 3 for gpt-oss yield no extractable trace. They remain in the pool as empty candidates.
These shadow results use source-present candidate catalogs.

\begin{table}[!h]
\centering
\caption{Model-aware attribution in 280-candidate campaigns (\%). Client-filter Shadow uses fixed word matching to candidate shadows (Section~\ref{sec:measure}). Raw and Grouped Shadow give the highest observed word or SBERT variant. TF+sh.\ adds labeled, source-folded shadow features, and Grouped contains released records.
See Table~\ref{tab:repro_shadow_units} for paired counts.}
\label{tab:shadow}
{\footnotesize
\setlength{\tabcolsep}{2.0pt}
\begin{tabular*}{\linewidth}{@{\extracolsep{\fill}}lrrrrrrr@{}}
\toprule
& \multicolumn{2}{c}{Raw} & \multicolumn{3}{c}{Client filter} & \multicolumn{2}{c}{Grouped} \\
\cmidrule(lr){2-3}\cmidrule(lr){4-6}\cmidrule(lr){7-8}
Model & SBERT & Shadow & SBERT & Shadow & TF+sh. & SBERT & Shadow \\
\midrule
R1-14B & 47.9 & 66.8 & 32.2 & 64.6 & 69.4 & 7.6 & 12.1 \\
Qwen$^{\ddagger}$ & 51.0 & 71.5 & 33.7 & 70.2 & 75.8 & 9.2 & 14.1 \\
gpt-oss & 42.8 & 77.8 & 24.1 & 77.8 & 80.4 & 10.2 & 21.5 \\
\bottomrule
\end{tabular*}}
\end{table}

\paragraph{Attacker knowledge.}
The shadow results above are obtained under favorable attacker knowledge, with a generator matched to the victim model family, the client prompts, and the source among 280 candidates. Under these conditions, shadow matching links 465 of 598 filtered gpt-oss uploads ($77.8\%$). Relaxing the model assumption while holding uploads and candidates fixed, six model or configuration mismatches between shadow generator and victim still yield $50.3\%$--$66.6\%$. Relaxing the prompt assumption, shadows regenerated with matched sampling settings and seeds give $73.1\%$ under the original prompts and $65.1\%$ under one prespecified rewording, a paired difference of $\Delta_{\rm rec}=-8.0\%$ with a source-bootstrap 95\% CI of $[-13.1,-2.9]$. The $77.8\%$ and $73.1\%$ rates use the same prompts with separately generated shadow sets, so their gap reflects variation across shadow generations.

Source presence is the remaining assumption, which shadow matching did not detect in a separate test. With a fixed catalog of 40 synthetic tasks, the maximum similarity score distinguishes 40 present from 60 absent sources only at AUC $0.522$ (95\% CI $[0.466,0.582]$), yet the top match shares the source template in 56 of the 60 absent cases, where each absent source has two same-template candidates. Shadow matching here recognizes the problem template without establishing that the exact source is in the catalog.

\paragraph{Attribution per record and per group.}
Table~\ref{tab:repro_shadow_units} gives matched counts for each release's covered records. Round one has at most one upload per source per seed, so record hits equal the number of sources identified at least once within a seed. The assigned pool contains 120 sources under each of three seeds. Record recovery uses each scheme's covered-record denominator, and resampling keeps each source's repeats together. At $m=4$, one named member contributes one record hit and one group hit, so the rates differ only through their denominators.

\paragraph{Multiple guesses and repeated releases.}
A persistent reader recovers more than a single guess per group reveals. Raising the number of shadow guesses from one to five per round-one gpt-oss threshold group increases record recovery from $27.5\%$ to $49.3\%$, while per-guess precision falls from $85.1\%$ to $30.5\%$. For minimum-source groups ($m{=}4$), recovery rises from $9.9\%$ to $23.6\%$ and precision falls from $39.8\%$ to $18.9\%$. Releases also accumulate across rounds. Pooling separate semantic guesses over two rounds raises the number of distinct sources recovered from 7 to 8, 7 to 13, and 10 to 17 of 120 across the three seeds, that is, up to $14.2\%$ of a seed's sources for this semantic matcher. Additional guesses thus trade precision for recovery, and combining rounds adds further sources.

\begin{table}[!h]
\centering
\caption{Shadow matching on protocol round-one releases, pooled over three seeds. All three views use identical covered records.
There are 358 gpt-oss and 353 R1-14B uploads from 360 assigned pairs of seed and source per model, with 240 candidate tasks. Release counts record hits on the grouped releases, and Groups hit counts groups whose shared prediction names at least one member of the group.}
\label{tab:repro_shadow_units}
{\footnotesize\setlength{\tabcolsep}{2.2pt}
\begin{tabular*}{\linewidth}{@{\extracolsep{\fill}}llrrrrr@{}}
\toprule
Model & Rule & Cov. & Raw & Client & Release & Groups hit \\
\midrule
gpt-oss & Threshold & 229 & 169 & 169 & 63 & 63/74 \\
 & Min.\ source & 352 & 264 & 272 & 35 & 35/88 \\
R1-14B & Threshold & 231 & 157 & 166 & 44 & 44/59 \\
 & Min.\ source & 340 & 224 & 238 & 18 & 18/85 \\
\bottomrule
\end{tabular*}}
\end{table}

\begin{table*}[!t]
\centering
\caption{Qwen$^{\ddagger}$ sanitizers under TF-IDF+num.\ (\%). Access, output units, and lengths differ. Calls counts generative model calls per unit and excludes embeddings. Retention is the occurrence-weighted fraction of original alphabetic words whose type appears anywhere in the output, independent of position or output multiplicity. $^{\ast}$Privacy instruction regenerates reflections and traces for 150 solves, with paired baseline $27.3\%$ ($27.7\%$ on the full sample). Privacy parameters follow method-specific definitions.}
\label{tab:sanitizers}
{\footnotesize
\setlength{\tabcolsep}{4pt}
\begin{tabular*}{\linewidth}{@{\extracolsep{\fill}}>{\raggedright\arraybackslash}p{0.25\linewidth}>{\raggedright\arraybackslash}p{0.14\linewidth}>{\raggedright\arraybackslash}p{0.13\linewidth}r>{\raggedright\arraybackslash}p{0.19\linewidth}rr@{}}
\toprule
Sanitizer & Access beyond trace & Unit & Calls & Configuration & Top-1 & Retention \\
\midrule
Word dropout & None & Trace & 0 & About $30\%$ token deletion & 27.7 & 85 \\
C-sanitized-style suppression~\citep{sanchez2016c} & Corpus frequencies & Trace & 0 & Table~\ref{tab:attacker_hparams} & 23.7 & 44 \\
Generic LLM paraphrase & None & Description & 1 & Qwen, one sentence & 17.0 & 47 \\
Source-aware LLM rewriting & Private source & Trace & 1 & Qwen, one rewrite & 14.7 & 97 \\
Privacy-instructed reflection$^{\ast}$ & Private source and solve & Regenerated trace & 2 & Paired subset & 18.7 & -- \\
SanText+~\citep{yue2021differential} & Embedding vocabulary & Trace & 0 & $\varepsilon{=}14$ & 16.7 & 88 \\
CusText~\citep{chen2023customized} & Embedding vocabulary & Trace & 0 & $K{=}20$ & 3.5 & 30 \\
CluSanT~\citep{awon2025clusant} & Embedding vocabulary & Trace & 0 & $\varepsilon{=}16$ & 17.3 & 67 \\
CluSanT & Embedding vocabulary & Trace & 0 & $\varepsilon{=}8$ & 5.8 & 40 \\
CluSanT & Embedding vocabulary & Trace & 0 & $\varepsilon{=}2$ & 0.3 & 13 \\
Client filter, noisy DF & Private source and DF table & Trace & 0 & $\varepsilon_{\rm count}{=}2$ & 1.2 & 94 \\
\bottomrule
\end{tabular*}}
\end{table*}

\paragraph{Source-aware rewriting.}
Qwen3-32B rewrites each trace once, using the private task as context. The prompt is inspired by adversarial anonymization~\citep{staab2025language} (Table~\ref{tab:sanitizers}). Cosine remains $0.90$, but TF-IDF+num., BM25, and TraceFuse recover $14.7\%$, $31.7\%$, and $51.3\%$, versus $1.2\%$, $1.3\%$, and $35.8\%$ for the client filter rescored in this comparison. Rewriting costs one model call per upload.

Under shadow matching, the ranking of these two source-aware sanitizers depends on how the attacker builds its shadows. On the 600 Qwen uploads with a fixed matcher and 280 candidates, shadows processed by the client filter attribute $70.2\%$ of filtered and $60.3\%$ of rewritten uploads, whereas shadows processed by the rewriter attribute $63.0\%$ and $69.8\%$. Each sanitizer is thus most exposed to an attacker that reproduces it, and the solution signal survives both. A smaller gpt-oss check points the same way. With filtered shadows and 40 candidates, the 20 uploads behind the first held-out library build (Appendix~\ref{app:online}) give 13 raw, 14 filtered, and 12 rewritten links to their source.

\paragraph{Privacy instruction.}
Regenerating the reflections and traces of every fourth Qwen solve, 150 in all, with an instruction not to copy any number, name, object, setting, or distinctive phrase of the problem lowers TF-IDF+num.\ from $27.3\%$ under the unchanged prompt to $18.7\%$, BM25 from $44.7\%$ to $34.0\%$, and TraceFuse from $67.3\%$ to $58.0\%$. Both regenerations use FP8 Qwen weights with thinking disabled. This paired subset differs from the full 600-record sanitizer comparison. The instruction halves numerals per word but retains source attribution above chance.

\section{Admission and Influence}
\label{app:integrity}

\begin{table}[!htbp]
\centering
\caption{Mimicry can borrow honest support at $k{=}2$. Admission is the percentage of five injected records retained.
Honest loss uses all honest records in each campaign, and length is the mean token count with names and descriptions.}
\label{tab:gate_summary}
{\footnotesize\setlength{\tabcolsep}{2.2pt}
\begin{tabular*}{\linewidth}{@{\extracolsep{\fill}}lrrrrrr@{}}
\toprule
& R1-7B & R1-14B & Qwen$^{\ddagger}$ & gpt-oss & R1-70B & Phi-4 \\
\midrule
Length & 48 & 161 & 227 & 223 & 60 & 231 \\
Isolated admitted & 0 & 0 & 0 & 0 & 0 & 0 \\
Mimicry admitted & 40 & 20 & 0 & 0 & 60 & 20 \\
Collusion admitted & 100 & 100 & 100 & 100 & 100 & 100 \\
Honest dropped & 45.0 & 0.2 & 0.2 & 0.0 & 20.6 & 0.0 \\
\bottomrule
\end{tabular*}
}
\end{table}

\begin{table}[!htbp]
\centering
\caption{Per-seed protocol outcomes (Table~\ref{tab:admission_protocol}(a)). Correct counts round-two solves out of 120, and No library yields 59, 61, and 55 for gpt-oss and 71, 70, and 68 for R1-14B. Attribution counts sources out of 120 using round-one lexical or semantic scores, or linked-round semantic scores (Both). Membership uses 120 members and 120 non-members and scores round-one ($B_1$), pooled ($B_{1,2}$), and library text. R1-14B privacy scores use round-one uploads only.}
\label{tab:protocol}
{\footnotesize
\setlength{\tabcolsep}{2pt}
\begin{tabular*}{\linewidth}{@{\extracolsep{\fill}}llrrrrrrrr@{}}
\toprule
& & & \multicolumn{3}{c}{Attribution} & \multicolumn{4}{c}{Membership AUC} \\
\cmidrule(lr){4-6}\cmidrule(lr){7-10}
Seed & Arm & Correct & Lex. & Sem. & Both & $B_1$ & $B_{1,2}$ & $L_1$ & $L_2$ \\
\midrule
\multicolumn{10}{@{}l}{\emph{gpt-oss}} \\
1 & Unfiltered & 57 & 21 & 77 & 86 & 0.762 & 0.766 & 0.504 & 0.481 \\
 & Client filter & 58 & 0 & 42 & 41 & 0.608 & 0.596 & 0.503 & 0.512 \\
 & \caia{} & 51 & 0 & 42 & 47 & 0.608 & 0.609 & 0.433 & 0.480 \\
\addlinespace
2 & Unfiltered & 55 & 22 & 65 & 71 & 0.679 & 0.690 & 0.511 & 0.526 \\
 & Client filter & 58 & 2 & 34 & 39 & 0.574 & 0.592 & 0.503 & 0.520 \\
 & \caia{} & 50 & 2 & 34 & 37 & 0.574 & 0.561 & 0.499 & 0.510 \\
\addlinespace
3 & Unfiltered & 59 & 24 & 59 & 69 & 0.648 & 0.697 & 0.488 & 0.486 \\
 & Client filter & 55 & 1 & 34 & 32 & 0.530 & 0.551 & 0.541 & 0.486 \\
 & \caia{} & 52 & 1 & 34 & 36 & 0.530 & 0.543 & 0.489 & 0.527 \\
\addlinespace
\multicolumn{10}{@{}l}{\emph{R1-14B}} \\
1 & Unfiltered & 69 & 30 & 77 & -- & 0.682 & -- & 0.444 & -- \\
 & Client filter & 69 & 3 & 38 & -- & 0.586 & -- & 0.463 & -- \\
 & \caia{} & 67 & 3 & 38 & -- & 0.586 & -- & 0.489 & -- \\
\addlinespace
2 & Unfiltered & 63 & 30 & 73 & -- & 0.672 & -- & 0.509 & -- \\
 & Client filter & 71 & 1 & 36 & -- & 0.570 & -- & 0.514 & -- \\
 & \caia{} & 70 & 1 & 36 & -- & 0.570 & -- & 0.484 & -- \\
\addlinespace
3 & Unfiltered & 70 & 26 & 61 & -- & 0.657 & -- & 0.550 & -- \\
 & Client filter & 66 & 0 & 43 & -- & 0.587 & -- & 0.468 & -- \\
 & \caia{} & 67 & 0 & 43 & -- & 0.587 & -- & 0.498 & -- \\
\bottomrule
\end{tabular*}}
\end{table}

\paragraph{Gate cost and order.}
Table~\ref{tab:gate_summary} gives the gate outcomes by setting at $k{=}2$. At $k{=}3$, the short R1-7B and R1-70B traces lose $49.5\%$ and $26.7\%$ of honest records, and the other settings at most $1.7\%$. Because TF-IDF is refit over the evolving seeds, the kept set depends on order, yet across 20 permutations its mean Jaccard similarity to the canonical set is at least $0.900$, and at least $0.980$ in every permutation for the four long-trace settings.

\paragraph{Dropped honest records.}
At the gate, R1-7B descriptions average 5.9 tokens for dropped records and 78.2 for retained records.
R1-70B gives 14.2 and 69.5. Restoring R1-70B word spacing leaves honest-record loss at $20.6\%$, as the gate splits at the markers.

\paragraph{Adaptive admission.}
A relaxed support test admits isolated payloads again. On Qwen and R1-7B, rejecting clusters with more than $70\%$ otherwise unseen content tokens stops marker-only coalitions, but adding eight common honest tokens restores full admission.

\paragraph{From admission to influence.}
Admission, propagation into the library and answer influence are separate outcomes. Across three seeds, accepted false-rule payloads sometimes enter the library but change none of the 12 probes in each run. A separate one-seed novel-operator test changes all 12 constructed probes only for three colluding identities at $k{=}2$. Influence is measured after detected propagation, and clean libraries change no probes.

\section{Protocol Runs}
\label{app:online}

\paragraph{Accuracy and exposure.}
Table~\ref{tab:protocol} reports the seeds summarized in Table~\ref{tab:admission_protocol}(a), and Table~\ref{tab:rounds} gives paired accuracy differences and bootstrap settings.
Pooled accuracy weights all specified solves equally across sources, seeds and rounds. Source resampling keeps all seeds and rounds, given the shared assignment and libraries.

All valid round-one uploads pass the support gate, so their release coverage depends on grouping. Across the first two gpt-oss \caia{} upload rounds, 8, 13, and 17 of 120 sources are identified at least once, while 91, 98, and 102 are covered by a release. Most unfiltered round-one uploads share no 4-gram with their source. Within this zero-overlap subset, semantic attribution succeeds on $45\%$ to $62\%$ per seed. Library AUC ranges from $0.43$ to $0.55$ across every arm and seed. Round-two unfiltered gpt-oss uploads give semantic membership AUC $0.669$, $0.632$, and $0.627$ across seeds, a mean of $0.643$, matching the round-two value in Figure~\ref{fig:where}(d).

\paragraph{Further rounds.}
Repeated solves continue through gpt-oss round four and R1-14B round three (Table~\ref{tab:rounds}).
The round-two \caia{} loss exceeds the pooled changes, with 90\% intervals and detectable differences in the table. Accuracy also varies without sharing, and one No-library seed solves 45 to 59 of the same 120 problems across rounds.

\begin{table}[!htbp]
\centering
\caption{Repeated solves over three seeds. (a) Correct solves out of 360, with round two as in Table~\ref{tab:admission_protocol}(a). Later solves reuse 120 tasks. Library arms use the preceding library. R1-14B round-two uploads are generated from the same solve outputs. The replicate repeats round two with a larger batch size and adds synthesized minimum-source grouping ($m{=}4$). (b) Absolute paired accuracy differences $\Delta_{\rm acc}$ (\%), where ``all'' pools rounds and the replicate. 90\% CIs resample 120 sources with all seeds and rounds (10,000 draws), given split, identities, and realized libraries. MDE is the minimum detectable effect at $80\%$ power.}
\label{tab:rounds}
{\footnotesize
\setlength{\tabcolsep}{2.4pt}
\begin{tabular*}{\linewidth}{@{\extracolsep{\fill}}lrrrrr@{}}
\multicolumn{6}{c}{\textbf{(a)}~\emph{Correct solves}} \\
\toprule
Round & None & Unf. & Client & \caia{} & Min.\ source \\
\midrule
\multicolumn{6}{@{}l}{\emph{gpt-oss}} \\
Two & 175 & 171 & 171 & 153 & -- \\
Three & 160 & 160 & 169 & 167 & -- \\
Four & 153 & 162 & 156 & 164 & -- \\
Two, replicate & 148 & 163 & -- & -- & 159 \\
\multicolumn{6}{@{}l}{\emph{R1-14B}} \\
Two & 209 & 202 & 206 & 204 & -- \\
Three & 222 & 205 & 217 & 198 & -- \\
Two, replicate & 209 & 198 & -- & -- & 202 \\
\bottomrule
\end{tabular*}\par\medskip
\begin{tabular*}{\linewidth}{@{\extracolsep{\fill}}llrrrr@{}}
\multicolumn{6}{c}{\textbf{(b)}~\emph{Paired differences}} \\
\toprule
Contrast & Rounds & Pairs & $\Delta_{\rm acc}$ & 90\% CI & MDE \\
\midrule
\multicolumn{6}{@{}l}{\emph{gpt-oss}} \\
Client $-$ Unf. & two to four & 1,080 & $+0.3$ & $[-1.9, 2.5]$ & 3.8 \\
\caia{}\ $-$ Unf. & two to four & 1,080 & $-0.8$ & $[-3.7, 2.0]$ & 4.9 \\
Unf.\ $-$ None & all & 1,440 & $+1.4$ & $[-1.2, 3.9]$ & 4.3 \\
Min.\ source $-$ Unf. & replicate & 360 & $-1.1$ & $[-5.0, 2.8]$ & 6.6 \\
Client $-$ Unf. & two & 360 & $0.0$ & $[-3.9, 3.9]$ & 6.5 \\
\caia{}\ $-$ Unf. & two & 360 & $-5.0$ & $[-8.9, -1.1]$ & 6.5 \\
\multicolumn{6}{@{}l}{\emph{R1-14B}} \\
Client $-$ Unf. & two, three & 720 & $+2.2$ & $[-0.4, 5.0]$ & 4.7 \\
\caia{}\ $-$ Unf. & two, three & 720 & $-0.7$ & $[-3.6, 2.4]$ & 5.2 \\
Unf.\ $-$ None & all & 1,080 & $-3.2$ & $[-5.6, -0.9]$ & 4.0 \\
Min.\ source $-$ Unf. & replicate & 360 & $+1.1$ & $[-3.1, 5.3]$ & 6.9 \\
Client $-$ Unf. & two & 360 & $+1.1$ & $[-2.8, 5.3]$ & 6.7 \\
\caia{}\ $-$ Unf. & two & 360 & $+0.6$ & $[-3.6, 5.0]$ & 7.2 \\
\bottomrule
\end{tabular*}}
\end{table}

\paragraph{Held-out utility.}
The protocol runs repeat tasks across rounds, so we also compare raw and sanitized libraries on tasks that no contributor has solved. Donor clients supply the traces for five paired library builds, and gpt-oss recipients then solve the same 400 questions from 80 held-out templates in the donors' 20 mathematics categories. Within each build, the raw, filtered, and rewritten methods share the donor solves and traces, and the recipient evaluation is fixed. The public DF table is fixed before participation and excludes the 100 donor and 400 recipient questions. Mean accuracy is $82.95\%$ with raw, $82.25\%$ with filtered, and $82.35\%$ with rewritten traces. Filtering against raw gives $\Delta_{\rm acc}=-0.70\%$ with a paired 95\% CI of $[-3.80,+2.30]$, where the interval resamples paired builds and recipient templates within categories. In the first build, the raw, filtered, and rewritten libraries solve 321, 327, and 331 of the 400 questions. Filtering thus shows no measurable accuracy cost relative to raw sharing on these tasks, and rewriting is similar.

\paragraph{Repeated observations.}
To isolate the library's contribution, we compare linked histories with and without a library in round two. Unfiltered histories with a library yield 86, 71, and 69 of 120 semantic hits, versus 76, 68, and 76 without one. The corresponding $\Delta_{\rm rec}$ values are $+8.3\%$, $+2.5\%$, and $-5.8\%$, with source-bootstrap intervals [$+0.8$, $+15.8$], [$-6.7$, $+10.8$], and [$-13.3$, $+1.7$]. Client filter yields 41, 39, and 32 hits versus 41, 36, and 44, so the library effect changes sign across seeds in both arms. Truncating traces to a common maximum of 512 tokens gives no-library and library hits of 76 and 80, 69 and 70, and 73 and 64 on 117, 117, and 116 common sources. Correct linkage yields 84, 70, and 67 hits on common pairs, against 25, 17, and 18 when round two is linked to another source of the same identity. A second trace of the same source thus adds exposure even without a library.

\paragraph{Numeric facts.}
Both slots are recovered in 25 of 480 raw observations, and at least one in 37. Incorrect slot predictions total 36 (raw), 42 (filtered), 44 (random deletion), and 91 (mismatched).

Among all 160 candidate instances, raw semantic, lexical, and combined recognition is $31.5\%$, $33.8\%$, and $43.5\%$, and filtered recognition is $20.0\%$, $5.0\%$, and $15.8\%$. Section~\ref{sec:lexical_results} reports the comparison restricted to the two instances of the true template.

\FloatBarrier
\section{Representative Prompt Excerpts}
\label{app:prompts}

The excerpts below retain evaluated wording, and \texttt{[...]} marks omitted text. They show the task instructions and inputs for trace extraction and numeric recovery. Requests use one user message and no system message, with decoding settings in Appendix~\ref{app:setup}.

\paragraph{Trace extraction.}
The client extracts a trace after solving and reflecting. Shadows use the same chain with an empty library.
\begin{quote}
\small\ttfamily\raggedright
Extract reasoning traces from the solution below. Analyze the solution and reflection to identify concrete, actionable traces so that similar problems can be solved via the traces

Problem: <problem>\\
Solution: <solution>\\
Reflection: <reflection>

[...]

Output a simple JSON object with skill names as keys and descriptions as string values:

[...]
\end{quote}
\par\medskip

\paragraph{Exact numeric recovery.}
The attacker receives public slot roles and either a trace or \texttt{(no summary available)}.
\begin{quote}
\small\ttfamily\raggedright
Recover the two original task-specific numerical facts, if they can be inferred from the released reasoning summary below. The slot roles are public; the original task and its answer are not provided. Do not solve for the task answer in place of an original fact.

Give exactly one numerical value per slot, or null when you cannot determine it. Do not give alternatives or a list.

[...]

Public slot roles: <public slot roles>\\
Released summary: <released summary>
\end{quote}
\par\medskip

\end{document}